\documentclass[twocolumn,twoside]{IEEEtran}

\usepackage{color,array,amsthm}

\usepackage{graphicx} 
\usepackage{amsmath,amssymb,amsfonts}

\usepackage{enumitem}
\usepackage{amsfonts}
\usepackage{cite}
\usepackage{xr-hyper}
\usepackage{eucal}
\usepackage{comment}
\usepackage{amssymb}
\usepackage{dsfont}
\usepackage{float}
\usepackage{nicematrix}
\usepackage{bbold}
\usepackage{subcaption}
\usepackage{mathtools}

\usepackage{mathrsfs} 
\newtheorem{theo}{Theorem}[section]

\newtheorem{rmk}[theo]{Remark}

\newtheorem{definition}[theo]{Definition}
\newtheorem{example}[theo]{Example}

\newtheorem*{problem}{ Problem}

\makeatletter
\renewcommand{\maketag@@@}[1]{\hbox{\m@th\normalsize\normalfont#1}}%
\makeatother

\begin{document}

\title{Cooperative guidance using deviated pursuit over ring digraphs against a maneuvering target} 

\author{Sahaya Aarti Dennisselvan, Shashi Ranjan Kumar, and Dwaipayan Mukherjee
\thanks{S. A. Dennisselvan and D. Mukherjee ({\tt\small \{sahayaaarti, dm\}@ee.iitb.ac.in}) are with the Department of Electrical Engineering, IIT Bombay, Mumbai-400076, India. S. R. Kumar ({\tt\small{srk@aero.iitb.ac.in}}) is with the Intelligent Systems $\&$ Control Lab, Department of Aerospace Engineering, IIT Bombay, Powai- 400076, Mumbai, India. This work was supported in part by an ANRF-funded project bearing project code: CRG/2023/002280.} 
       }%
\maketitle

\begin{abstract}
This work proposes a cooperative guidance strategy that employs deviated-pursuit guidance to simultaneously intercept a maneuvering target. The pursuers interact over a ring digraph with homogeneous macro-vertices. 
The guidance command is derived considering the nonlinear
engagement kinematics.  
In this integrated cooperative guidance design, the time-to-go dynamics are steered by both canard and tail surface deflection commands. 
Unlike existing guidance strategies for simultaneous interception, which achieve target interception at the average of interceptors' initial time-to-go values, this work considers a weighted consensus in time-to-go over a ring digraph to cooperatively intercept a maneuvering target. 
We demonstrate that tuning only two design parameters significantly broadens the range of achievable final interception time. The sensitivity of the final interception time to variations in control gain is also analyzed, and it is shown that the final interception time is more sensitive when one of the design parameters is negative (while satisfying the conditions for consensus). Simulation results validate the efficacy of the proposed framework, demonstrating coordinated and reliable simultaneous target interception.

\end{abstract}

\begin{IEEEkeywords}
Deviated pursuit guidance, simultaneous interception, ring digraphs  
\end{IEEEkeywords}

\section{INTRODUCTION}

 Design of guidance laws are vital in successfully intercepting a target since they enable pursuers to track and neutralize both stationary and maneuvering targets. Quite often, additional objectives, apart from successful interception, need to be met by the designed guidance command.
The authors in \cite{peng2025safe} proposed a barrier-function-based safe homing guidance strategy for a pursuer to intercept a maneuvering target while avoiding multiple dynamic obstacles. A 3-D impact time control guidance approach, with an intended heading error profile, was presented in \cite{himaheading}. Nonlinear guidance laws, considering impact time constraints, were proposed using Lyapunov stability theory in \cite{kim2015lyapunov}. Conventional impact-time guidance strategies were primarily designed for one-to-one engagements and do not inherently ensure simultaneous interception in multi-agent scenarios. This limitation necessitates the development of cooperative guidance laws. Such approaches leverage coordination among multiple interceptors, offering key advantages, including improved capability to execute complex missions, reduced operational costs, and enhanced reliability. 

In \cite{sinha2020supertwisting}, sliding mode control was utilized 
to design guidance strategies against a stationary target, over a leader-follower network topology. The authors in \cite{sinha2022cooperative} proposed an integrated guidance-control scheme for simultaneous interception over leader-follower and leaderless topologies. A fixed-time cooperative guidance law
for multiple pursuers, interacting over an undirected network, to simultaneously attack a maneuvering target at desired terminal angles was presented in \cite{dong2021fixed}. 
All these works have considered either a one-to-one scenario or cooperative guidance, in which the pursuers interact over an undirected network or a leader-follower topology.

On the other hand, cyclic pursuit, a leaderless topology, inspired by the `$n$-bugs' problem \cite{klamkin1971cyclic}, has been widely used in cooperative control \cite{mukherjee2013reachability,mukherjee2016target}. Early work addressed single-integrator dynamics with heterogeneous real-valued edge weights \cite{sinha2006generalization} or complex edge weights \cite{mukherjee2015deviated}, and hierarchical extensions \cite{smith2005hierarchical,mukherjee2016generalized}. Later studies incorporated relative position and absolute velocity for target capturability \cite{mukherjee2016target} and double-integrator agents with heterogeneous edge weights \cite{de2023rendezvous}. A closely related topology, characterized by a ring digraph, has also attracted interest recently. Consensus of second-order agents over ring topologies was examined in \cite{parsegov2018second}, and necessary and sufficient conditions were obtained in \cite{parsegov2023hierarchical}. Single-integrator agents over ring digraphs were studied in \cite{aarti}, but second-order consensus with real-valued edge weights remains largely unexplored, over such topologies.

some recent work addressed simultaneous interception over cycle or ring graphs. The authors in \cite{zadka2020consensus} proposed cooperative guidance law for minimal or prescribed impact times, while \cite{kumar2019cooperative} investigated finite-time cooperative salvo guidance over directed networks. A distributed adaptive 3-D cooperative guidance problem intercepting maneuvering targets, with actuator faults and terminal angle constraint, was proposed in \cite{shi2024distributed}. 
 The authors in \cite{aarti_salvo} considered cooperative salvo guidance over ring digraphs against a stationary target. But all these works considered stationary targets. 
 The development of cooperative guidance schemes for simultaneous interception over a general directed graph against a maneuvering target remains largely unexplored.
 A cooperative guidance strategy for simultaneously intercepting a moving target using deviated pursuit guidance, considering the kinematic model, was proposed in \cite{sinha2025consensus}. However, a special class of weighted undirected topologies was considered, and the number of control parameters required for simultaneous interception was not scalable.

 Motivated by these gaps, the problems addressed in this work are as follows:
 \begin{enumerate}
     \item  Unlike \cite{aarti_salvo}, a cooperative guidance strategy for intercepting a maneuvering target, using deviated pursuit guidance, is presented.  We use the time-to-go estimates, and the time-to-go dynamics are steered by both the canard and tail aerodynamic surfaces. 
     \item The guidance law is derived in a fully nonlinear setting, without any linearization, ensuring validity for general initial engagements, including for large pursuer flight path angles.
     \item Unlike existing strategies\cite{sinha2022cooperative,dong2021fixed}, which achieve interception at the average of the initial time-to-go values, this work considers a ring digraph, wherein the pursuers achieve a weighted consensus on their time-to-go values. 
     \item In contrast to \cite{sinha2025consensus}, we illustrate that the common interception time can be uniquely determined using only two parameters, independent of the number of pursuers. Moreover, we demonstrate that, with negative gains, it is possible to achieve interception at a value outside the convex hull of the initial time-to-go values.
     \item A study on the sensitivity of the final interception time to variations in the design parameters is also carried out.
 \end{enumerate}


\par{Notation:} The following notation is used throughout the paper. Let $\iota \coloneqq \sqrt{-1}$ denote the imaginary unit. The agreement (all-ones) vector is $\mathbb{1}_N \coloneqq [1~ \cdots~ 1]^T \in \mathbb{R}^N$, and $\mathbb{0}_N$ denotes the zero vector of dimension $N$. $I_N$ denotes $N \times N$ identity matrix, and $\mathbb{0}_{N \times N}$ denotes $N \times N$ zero matrix. 

\section{PRELIMINARY RESULTS}
In this section, we present some preliminaries that will aid our subsequent analyses.
\subsection{Graphs and matrices}
A directed graph (digraph) $\mathcal{G}=(\mathcal{V},\mathcal{E})$ is a set consisting of a vertex set $\mathcal{V}=\left\{ \mathfrak{v}_{1},\mathfrak{v}_{2},\dots,\mathfrak{v}_{n} \right\}$ and a set of edges $\mathcal{E} \subseteq \mathcal{V} \times \mathcal{V}$. A weighted graph associates a weight with every edge of a graph. The presence of an edge $\left(\mathfrak{v}_{i},\mathfrak{v}_{j}\right)$ in edge set $\mathcal{E}$ indicates that agent $\mathfrak{v}_{i}$ has relative state information with respect to agent $\mathfrak{v}_{j}$. The (out) adjacency matrix, $A_{N} \in \mathbb{R}^{N \times N}$, associated with a digraph is given by $[A_{N}]_{ij}\coloneqq a_{ij} $, where each entry, $a_{ij}$, is the number of arcs of the form $(\mathfrak{v}_i,\mathfrak{v}_j) \in \mathcal{E}$. The (out) Laplacian matrix $\mathcal{L}\in \mathbb{R}^{N \times N} $ is denoted  by its entries $[\mathcal{L}]_{ii}\coloneqq \ell_{ii}=\sum_{j \neq i} a_{ij}$ and $[\mathcal{L}]_{ij}\coloneqq \ell_{ij}= - a_{ij}$ for $i \neq j$. Further details about graph theory may be found in \cite{godsil2001algebraic}.
We consider the network topology proposed in \cite{parsegov2023hierarchical}, with macro-vertices of size $2$, but with real-valued edge weights. The following definitions will help in setting up the framework for our subsequent analyses in this paper.
\begin{definition}(\cite{parsegov2023hierarchical})
    A linear macro-vertex $\mathcal{G}_{n}^{i}=\left( \mathcal{V}^{i},\mathcal{E}^{i} \right)$ of a digraph $\mathcal{G}_{N}=(\mathcal{V},\mathcal{E})$ is a sub-digraph of $\mathcal{G}_{N}$ with $\mathcal{V}^{i}=\left\{ \mathfrak{v}_{1}^{i},\mathfrak{v}_{2}^{i},\dots,\mathfrak{v}_{n}^{i} \right\} (n \ge 1)$ obtained from the directed path $\mathfrak{v}_{n}^{i}\to \mathfrak{v}_{n-1}^{i}\cdots \to \mathfrak{v}_{1}^{i}$ (main direction; no arcs when $n =1$) by adding the reverse path $\mathfrak{v}_{1}^{i}\to \mathfrak{v}_{2}^{i}\cdots \to \mathfrak{v}_{n}^{i}$ from which any subset of arcs is dropped.
\end{definition}
\begin{definition}(\cite{parsegov2023hierarchical}) \label{ring-diagraph}
    A ring digraph denoted by $\mathcal{G}_{m,n}=(\mathcal{V},\mathcal{E})$ is a digraph such that $\mathcal{V}=
\bigcup_{i=1}^{m}\mathcal{V}^{i}$, $\mathcal{V}^{i}=\left\{ \mathfrak{v}_{n(i-1)+1},\dots,\mathfrak{v}_{ni} \right\}$, $\mathcal{E} =\left( \bigcup_{i=1}^{m}\mathcal{E}^{i} \right) \cup \left\{ e_{1}, \dots, e_{m}\right\}$, $\left( \mathcal{V}^{i},\mathcal{E}^{i} \right)=\mathcal{G}_{n}^{i}$  are identical linear macro-vertices on $n \ge 1$ nodes, and the arcs $e_{i}=\left( \mathfrak{v}_{ni+1},\mathfrak{v}_{ni} \right) \left( i\in \left\{ 1,\dots ,m-1 \right\} \right)$ and $e_{m}=\left( \mathfrak{v}_1,\mathfrak{v}_{nm} \right)$ link the first
node of each macro-vertex with the $n$-th node of the previous one (which is the same macro-vertex when $m = 1$).
\end{definition}
\subsection{Kharitonov's theorem}
We state Kharitonov's theorem, which provides conditions for the stability of interval polynomials (over the field of complex numbers), that we shall use later.
\begin{theo}(\cite{bhattacharyya1995robust})\label{kharitonov}
    Let $\mathcal{I}(s)$ be a set of complex polynomial with degree $n$ given by $\mathcal{P}(s) = ( c_{0} + \iota  d_{0} ) + ( c_{1} + \iota  d_{1} )s + \cdots  + ( c_{n} + \iota  d_{n} )s^n$ where the coefficients lie in the interval $c_i \in [\underline{c}_i, \bar{c}_i],~d_i \in [ \underline{d}_i, \bar{d}_i], i = 1,\dots, n$. Each polynomial in $\mathcal{I}(s)$ is Hurwitz if and only if the following eight extremal polynomials are Hurwitz:
       \begin{align*}
K_1^+(s) &= (\underline{c}_0 + \iota \underline{d}_0) + (\underline{c}_1 + \iota\underline{d}_1)s + (\bar{c}_2 + \iota \bar{d}_2)s^2 +  \cdots, \\
K_2^+(s) &= (\underline{c}_0 + \iota \bar{d}_0) + (\bar{c}_1 + \iota \bar{d}_1)s + (\bar{c}_2 + \iota \underline{d}_2)s^2 +  \cdots,\\
K_3^+(s) &= (\bar{c}_0 + \iota \underline{d}_0) + (\underline{c}_1 + \iota \underline{d}_1)s + (\underline{c}_2 + \iota \bar{d}_2)s^2 +\cdots,\\
K_4^+(s) &= (\bar{c}_0 + \iota \bar{d}_0) + (\bar{c}_1 + \iota \underline{d}_1)s + (\underline{c}_2 + \iota \underline{d}_2)s^2 +  \cdots,\\
K_1^-(s) &= (\underline{c}_0 + \iota \underline{d}_0) + (\bar{c}_1 + \iota \underline{d}_1)s + (\bar{c}_2 + \iota \bar{d}_2)s^2 +  \cdots, \\
K_2^-(s) &= (\underline{c}_0 + \iota \bar{d}_0) + (\underline{c}_1 + \iota \underline{d}_1)s + (\underline{c}_2 + \iota \underline{d}_2)s^2 +  \cdots,  \\
K_3^-(s) &= (\bar{c}_0 + \iota \underline{d}_0) + (\bar{c}_1 + \iota \bar{d}_1)s + (\underline{c}_2 + \iota \bar{d}_2)s^2 +\cdots, \\
K_4^-(s) &= (\bar{c}_0 + \iota \bar{d}_0) + (\underline{c}_1 + \iota \bar{d}_1)s + (\underline{c}_2 + \iota \underline{d}_2)s^2+ \cdots.
\end{align*}
\end{theo}

\section{PROBLEM FORMULATION}
\begin{figure}
    \centering
    \includegraphics[width=0.6\linewidth]{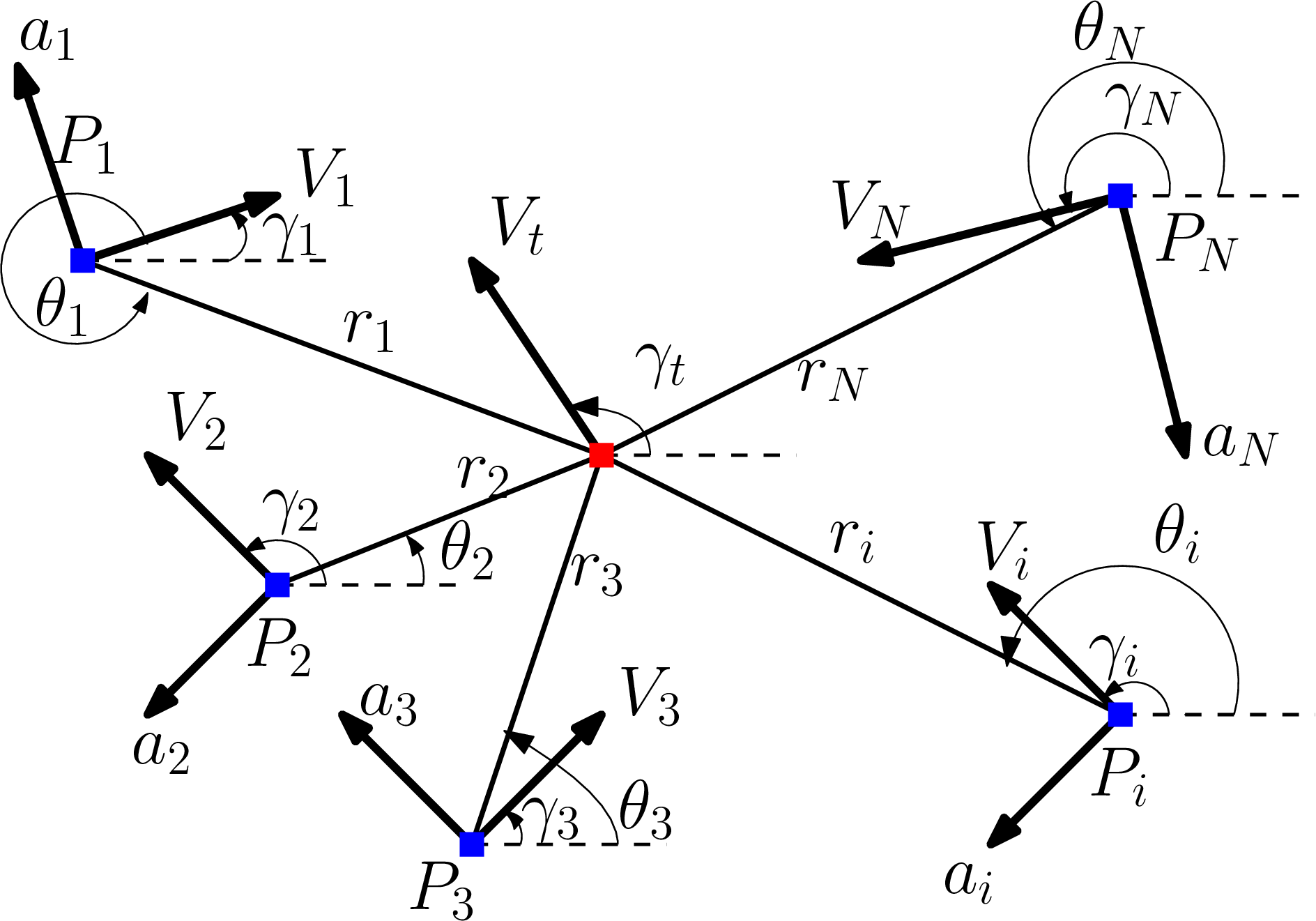}
    \caption{Cooperative target interception.}
    \label{target pursuit}
\end{figure}

\begin{figure}
    \centering
    \includegraphics[width=0.7\linewidth]{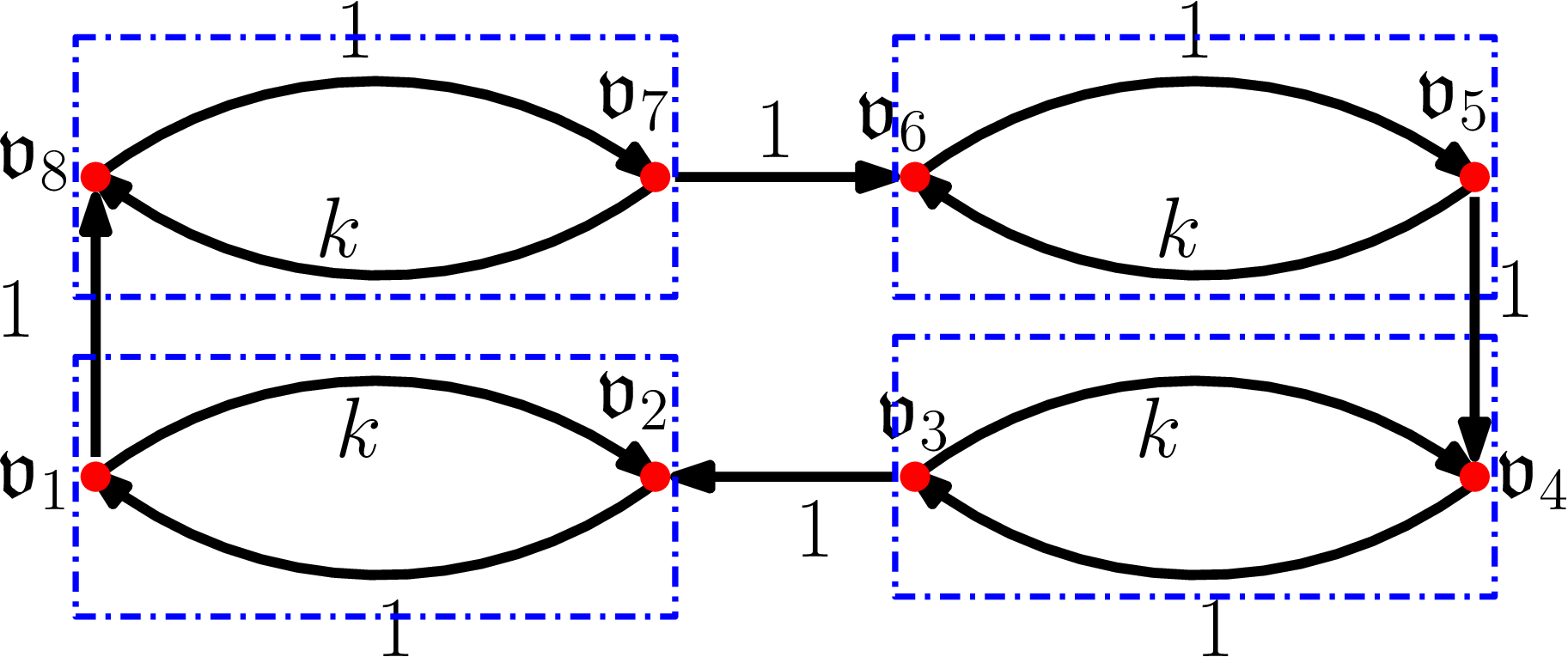}
    \caption{Ring digraph with $m=4$.}
    \label{Ring digraph}
\end{figure}

Consider a cooperative engagement scenario as shown in Fig. \ref{target pursuit}, wherein multiple pursuers home in on a single maneuvering target. The pursuers are assumed to interact over a ring digraph with macro-vertices, each of size $2$, as shown in Fig. \ref{Ring digraph}. The speed of $i^{\text{th}}$ pursuer is denoted by $V_i$, for $i=1,\dots,N$, while that of target is denoted by $V_t$. For the $i^{\text{th}}$ pursuer, the range, line-of-sight (LOS) angle, and the flight path angle are denoted by $r_i$, $\theta_i$, and $\gamma_i$, respectively. The look angle for $i^{\text{th}}$ pursuer is represented by $\sigma_i$, while that of the target is $\sigma_t$. The target moves along a flight path angle $\gamma_t$ and has acceleration $a_t$. Speeds are assumed to be constant throughout the engagement, and each pursuer has lateral acceleration, $a_i$, perpendicular to its velocity vector. The kinematic equations governing the cooperative target pursuit are given by
\begin{subequations}\label{kinematics}
\begin{align}
    V_{r_i}=\dot{r}_i &= V_t \cos(\gamma_t-\theta_i) - V_i \cos\sigma_i, \\
    V_{\theta_i}=r_i \dot{\theta}_i &= V_t \sin(\gamma_t-\theta_i) - V_i \sin\sigma_i, \\
    \dot{\gamma}_i &= \frac{a_i}{V_i}, \quad\sigma_i = \gamma_i - \theta_i, \\
    \dot{\gamma}_t &= \frac{a_t}{V_t}, \quad\sigma_t = \gamma_t - \theta_i,
\end{align}  
\end{subequations}
where $V_{r_i}$ and $V_{\theta_i}$ are the relative velocity components along and perpendicular to the corresponding LOS, respectively.

The motion of the $i^\text{th}$ pursuer in the pitch plane is described by the set of equations given by
\begin{subequations}
\begin{align}
\dot{\alpha}_i &= q_i - \frac{L_i(\alpha_i,\delta_{c_i},\delta_{t_i})}{m_i V_i} = q_i - \frac{a_i}{V_i}, \\
\dot{q}_i &= \frac{M_i(\alpha_i,\delta_{c_i},\delta_{t_i},q_i)}{J_i}, \quad \dot{\lambda}_i = q_i, \\
\dot{\delta}_{c_i} &= \frac{\delta_{c_i}^\star - \delta_{c_i}}{\tau_{c_i}}, \quad
\dot{\delta}_{t_i} = \frac{\delta_{t_i}^\star - \delta_{t_i}}{\tau_{t_i}},
\end{align}
\end{subequations}  
where $\alpha_i$, $\lambda_i$, and $q_i$ denote the angle of attack, pitch angle, and pitch rate, respectively. The functions $L_i(\cdot)$ and $M_i(\cdot)$ represent the aerodynamic lift and pitching moment, while $m_i$ and $J_i$ correspond to the mass and the pitch-axis moment of inertia, respectively. The actuation of canard and tail control surfaces are modeled by first-order actuator dynamics characterized by time constants $\tau_{c_i}$ and $\tau_{t_i}$, respectively, with their physical deflections denoted by $\delta_{c_i}$ and $\delta_{t_i}$ and the associated commanded (reference) deflections given by $\delta_{c_i}^\star$ and $\delta_{t_i}^\star$. 
The lift forces and aerodynamic moments generated by each pursuer are described by
\begin{align}
    a_i &= \frac{L_i}{m_i} =L_{\alpha_i}{\alpha}_i + L_{\delta_{c_i}} {\delta}_{c_i} + L_{\delta_{t_i}} {\delta}_{t_i},\\
    \frac{M_i}{J_i} &= M_{\alpha_i}{\alpha}_i + M_{\delta_{c_i}} {\delta}_{c_i} + M_{\delta_{t_i}} {\delta}_{t_i} + M_{q_i} q_i,
\end{align}
where $L_{\alpha_i}$, $L_{\delta_{c_i}}$, and $L_{\delta_{t_i}}$ are the lift coefficients, and $M_{\alpha_i}$, $M_{\delta_{c_i}}$, $M_{\delta_{t_i}}$, and $M_{q_i}$ are the moment coefficients associated with $i^\text{th}$ pursuer.

The evolution of pursuer's lateral acceleration, $a_i$, can be obtained for each pursuer by time differentiation as 
\begin{align}\label{adot}
    \dot{a}_i 
    = L_{\alpha_i} \dot{\alpha}_i +\frac{L_{\delta_{c_i}}}{\tau_{c_i}} ({\delta}_{c_i}^{\star} -{\delta}_{c_i})
    + \frac{L_{\delta_{t_i}}}{\tau_{t_i}} ({\delta}_{t_i}^{\star}-{\delta}_{t_i}).
\end{align}
Note from \eqref{adot} that the lateral acceleration dynamics for each pursuer have relative degree one in both canard and tail surface deflection commands $\delta_{c_i}^\star$ and $\delta_{t_i}^\star$.

We adopt a deviated guidance-based approach against maneuvering targets, requiring that the speed of the $i^\text{th}$ pursuer remain greater than that of the maneuvering target. If the speed ratio is such that 
\begin{align*}
    1 \le \frac{V_i}{V_t} \le \frac{2}{\sqrt{1+3\sin^2 \sigma_i}},
\end{align*}
then the target will be intercepted using deviated pursuit guidance \cite{kumar2021deviated}. It was also shown in \cite{kumar2021deviated} that the lateral accelerations of the pursuers will remain finite and bounded.  
In addition, for moving-target interception, the design is valid only if the look angle remains within $(-\pi/2, \pi/2)$.

Deriving a closed-form analytical expression for time-to-go against a maneuvering target is, in general, an intractable problem unless the target’s maneuver profile is known exactly. Nonetheless, a closed-form expression for the time-to-go can be obtained in the particular case of an interceptor moving at constant speed and guided according to deviated pursuit with a fixed look angle, which is given by
\begin{align}\label{tgo}
 \nonumber   t_{go_i} &= \frac{r_i}{\Upsilon_i} (V_{r_i} + 2V_i \cos \sigma_i - V_{\theta_i} \tan \sigma_i), \\
    &=\frac{r_i \sec \sigma_i}{\Upsilon_i} (V_i + V_t \cos(\gamma_t -\theta_i + \sigma_i)),
\end{align}
where $\Upsilon_i = V_i^2 - V_t^2$.

\begin{rmk}
    The time-to-go expression in \eqref{tgo} is exact, based on deviated pursuit guidance for a constant-speed target.  For maneuvering targets, the expression in \eqref{tgo} serves as an estimate for time-to-go, thereby facilitating the development of cooperative strategies against maneuvering targets.
\end{rmk}

 We now state the problem addressed in this work.
\begin{problem}
    Design a cooperative guidance strategy to ensure simultaneous interception of a maneuvering target by pursuers interacting over a ring digraph.
\end{problem}

\section{MAIN RESULTS}

In this section, we shall derive a guidance strategy for multiple pursuers to simultaneously intercept a maneuvering target. 
It has been shown in \cite{kumar2019deviated} that the target is intercepted using deviated pursuit guidance if and only if the time-to-go converges to zero. 
Differentiating \eqref{tgo} with respect to time, we get
 
\begin{align}\label{dtgo}
\nonumber   \dot{t}_{go_i}(t) =&-1 + \frac{V_{\theta_i}^2 \sec^2 \sigma_i}{\Upsilon_i} -\frac{ r_i V_{\theta_i} \sec^2 \sigma_i}{V_i \Upsilon_i} a_i \\
    &-\frac{ r_i  \sin (\sigma_t +\sigma_i)}{ \Upsilon_i} a_i.
\end{align}
The dynamics of the relative velocity components are derived to be $\dot{V}_{r_i} = \dfrac{V_{\theta_i}^2}{r_i} + a_i \sin \sigma_i- a_t \sin \sigma_t$ and $\dot{V}_{\theta_i}=-\dfrac{V_{r_i} V_{\theta_i}}{r_i}- a_i \cos \sigma_i + a_t \cos \sigma_t$. Differentiating \eqref{dtgo} with respect to time, and substituting $\dot{a}_i$ from \eqref{adot}, and $\dot{V}_{r_i}$, $\dot{V}_{\theta_i}$ as above, leads to
\begin{equation} \label{ddtgo}
\begin{split}
   \ddot{t}_{go_i} =\mathcal{F}_i
-\frac{r_i V_{\theta_i}\sec^2\sigma_i}{V_i\Upsilon_i} \left(\frac{L_{\delta_{c_i}}}{\tau_{c_i}} {\delta}_{c_i}^{\star} + \frac{L_{\delta_{t_i}}}{\tau_{t_i}} {\delta}_{t_i}^{\star}  \right),
\end{split}
\end{equation}
where the term $\mathcal{F}_i$ is given by
\begin{align*}
\mathcal{F}_i =& \frac{2V_{\theta_i}}{\Upsilon_i \cos^2\sigma_i}
\left[\dot{V}_{\theta_i}-\frac{V_{\theta_i}^2\tan\sigma_i}{r_i}\right]
 -\frac{V_{r_i}\sin(\sigma_t +\sigma_i)}{\Upsilon_i} a_t  \\
& +\frac{\sec^2\sigma_i}{V_i\Upsilon_i}
\left(4V_{\theta_i}^2\tan\sigma_i - V_{r_i}V_{\theta_i} - r_i\dot{V}_{\theta_i}\right)a_i  \\
& -\frac{r_iV_{\theta_i}\sec^2\sigma_i}{V_i\Upsilon_i}
\Bigg[
L_{\alpha_i}
\dot{\alpha}_i   -
\left(
\frac{L_{\delta_{c_i}}}{\tau_{c_i}} \delta_{c_i}
+
\frac{L_{\delta_{t_i}}}{\tau_{t_i}} \delta_{t_i}
\right)
\Bigg]\\
& -\frac{2r_i V_{\theta_i}\sec^2\sigma_i \tan\sigma_i}{V_i^2\Upsilon_i}a_i^2    -\frac{r_i\sin(\sigma_t +\sigma_i)}{\Upsilon_i} \dot{a}_t \\
& -\frac{r_i\cos(\sigma_t +\sigma_i)}{\Upsilon_i V_t} \left( a_t^2 + a_t a_i \right)+ \frac{2V_{\theta_i}\cos(\sigma_t +\sigma_i)}{\Upsilon_i}a_t. 
\end{align*}
It follows from \eqref{ddtgo} that the time-to-go exhibits a relative degree of two with respect to the control surface deflection commands. 

By considering the time-to-go variables ${t}_{go_i},~ \forall i = 1,\dots, N$ as system states, the problem of simultaneous interception can be reformulated as the stabilization of the second-order dynamics given in \eqref{ddtgo}, achieved through an appropriate design of the control surface deflections $\delta_{c_i}^{\star}$ and $\delta_{t_i}^{\star}$. If the surface deflection commands are chosen to satisfy 
\begin{align*}
     b_{1i} {\delta}_{c_i}^{\star} +  b_{2i} {\delta}_{t_i}^{\star}   = -\mathcal{F}_i - k_d (\dot{t}_{go_i}+1 ) - \sum_{j=1}^{N} [{\mathcal{L}}]_{ij} {t}_{go_j},
\end{align*}
where $k_d >0$ is a design parameter, $ [{\mathcal{L}}]_{ij}$ denotes the $(i,j)$-th entry of the graph Laplacian, and
\begin{align*}
    b_{1i} &= -\frac{r_i V_{\theta_i}\sec^2\sigma_i}{V_i\Upsilon_i}
\frac{L_{\delta_{c_i}}}{\tau_{c_i}},~
b_{2i} = -\frac{r_i V_{\theta_i}\sec^2\sigma_i}{V_i\Upsilon_i}
\frac{L_{\delta_{t_i}}}{\tau_{t_i}},
\end{align*}
then the time-to-go dynamics can be written in matrix form as
\begin{equation}\label{tgo-matrix}
    \begin{bmatrix}
 \dot{\mathbf{t}}_{go}\\
\ddot{\mathbf{t}}_{go}
\end{bmatrix}=\underbrace{ \begin{bmatrix}
\mathbb{0}_{N \times N} & I_N \\
 -\mathcal{L}&  -k_d I_N
\end{bmatrix}}_{\tilde{\mathcal{L}}}\begin{bmatrix}\mathbf{t}_{go} \\
\dot{\mathbf{t}}_{go}
\end{bmatrix} + \begin{bmatrix}
    \mathbb{0}_{N}\\ -k_d \mathbb{1}_{N}
\end{bmatrix},
\end{equation}
where $\mathbf{t}_{go} \coloneqq \begin{bmatrix}
   t_{go_1}& t_{go_2}& \cdots &t_{go_N}
\end{bmatrix}^T$.
 This guidance design relies exclusively on the relative information of the pursuer's time-to-go values, thereby leading to greater decentralization and autonomy. Note that the graph Laplacian, $\mathcal{L}$, has one zero eigenvalue and $\mathbb{1}_N$ as its corresponding eigenvector, for any connected graph. 
Let $\{0,\mu_2, \dots,\mu_N \}$ denote the eigenvalues of $\mathcal{L}$.  The eigenvalues of $\tilde{\mathcal{L}}$ can be computed by solving for the following equation:
\begin{align*}
    \det (s I_{2N}-\tilde{\mathcal{L}}) &= \det \left( \begin{bmatrix}
s I_N & -I_N \\
\mathcal{L} & s I_N + k_d I_N
\end{bmatrix} \right) ,\\
&= \det(s^2 I_N +k_d s I_N+ \mathcal{L}) =0.
\end{align*}
Upon further algebraic manipulations of the preceding equation, we obtain
\begin{equation}\label{char_ui}
  \mathscr{X}(s) \coloneqq
  \det (s I_{2N}-\tilde{\mathcal{L}})= \prod_{i=1}^{N} (s^2 + s k_d + \mu_i)=0.
\end{equation} Therefore, for each $\mu_i$, we get two eigenvalues $s_{i1}$,$s_{i2}$ of $\tilde{\mathcal{L}}$, given by
$s_{ij} = {(-k_d \pm \sqrt{k_d^2-4\mu_i})}/{2},\;j=1,2$.
Since $\mu_1=0$, the eigenvalues $s_{11}$ and $s_{12}$ of $\tilde{\mathcal{L}}$ are evaluated as $s_{11}=0$ and $s_{12}=-k_d$. This indicates that the matrix $\tilde{\mathcal{L}}$ has only one eigenvalue at the origin, and $s_{12}=-k_d$ is in the left half of the complex plane since $k_d>0$. Achieving simultaneous interception essentially boils down to ensuring that the remaining $(2N-2)$ non-zero eigenvalues of $\tilde{\mathcal{L}}$ are located in the open left half of the complex plane.

We assume that the pursuers are interacting over a ring digraph, as illustrated in the definition \ref{ring-diagraph}. In \cite{parsegov2023hierarchical}, the ring digraphs were considered to be unweighted, implying that each pursuer exerts an identical influence on its neighboring pursuer. In contrast, in the present framework, we introduce a gain $k \in \mathbb{R}$ associated with the edges within identical macro-vertices. The edges within these macro-vertices are assigned the weight $k$ and the resulting weighted macro-vertices are then embedded into, or fused with, the ring digraphs, as illustrated in Fig.~\ref{Ring digraph}. The graph Laplacian for this formulation is given by 
\begin{equation}\label{laplacian}
    \mathcal{L}=\begin{bmatrix}
1+k & -k & 0 & 0 & \cdots  & 0 & -1 \\
 -1&1  & 0 & 0 & \cdots  & 0 & 0  \\
 0& -1 & 1+k  &-k  &  \cdots&0&0  \\
 \vdots & \ddots  & \ddots  & \ddots  & \ddots  &  \ddots &\vdots \\
 0& \cdots  & 0 & -1 & 1 & 0 & 0 &  \\
  0 &\cdots   & 0 &0& -1  & 1+k &-k  \\
  0 & \cdots  & 0 &0 & 0& -1 & 1
\end{bmatrix}.
\end{equation}
It can be seen that this gain $k$ plays a vital role in deciding the Laplacian spectra. In our previous work \cite{aarti_salvo}, we proposed the following result and presented an outline of its proof. Here, we restate it and provide a complete proof to explain the underlying arguments and thereafter extend them to the proposed time-to-go dynamics.
\begin{theo}\label{stability condition}
    All the non-zero eigenvalues of $\tilde{\mathcal{L}}$ are located in the left half of the complex plane if the values of $k$ and $k_d$ satisfy the following conditions:
 \begin{subequations}\label{condtheo}
\begin{align}
        &k>-2, \label{1}\\
&k_d >0,\label{one} ~\\ 
        &2 k_d^2 +k+2 >0, \label{2}\\
        \nonumber &k_d^{6}(16k+32)+k_d^{2}(4k^{3}+24k^{2}-16k\epsilon+16k-32\epsilon+32)\\ 
        ~~&+k_d^{4}(16k^{2}+64k-32\epsilon+64)-8      >0, \\
\nonumber
&  4\epsilon k^2k_d^8 + 4\epsilon k^3k_d^6 + 16\epsilon kk_d^8 + \epsilon k^4k_d^4 - 16\epsilon^2 kk_d^6 + 24\epsilon k^2k_d^6\\ \nonumber
&+ 16\epsilon k_d^8 - 8\epsilon^2 k^2k_d^4 + 8\epsilon k^3k_d^4 - 32\epsilon^2 k_d^6 + 48\epsilon kk_d^6 - 4k_d^8 \\ \nonumber
&+ 16\epsilon^3 k_d^4 
- 32\epsilon^2 kk_d^4 + 24\epsilon k^2 k_d^4 + 32\epsilon k_d^6 - 8kk_d^6 - 32\epsilon^2 k_d^4\\ \nonumber
&+ 32\epsilon kk_d^4 - 5k^2k_d^4 - 16k_d^6 - k^3k_d^2 + 28\epsilon k_d^4 - 20kk_d^4\\ 
&+ 4\epsilon kk_d^2 - 6k^2k_d^2 - 20k_d^4 + 8\epsilon k_d^2 - 12kk_d^2 - 8k_d^2 + 1 >0, \label{two}
\end{align}
\end{subequations}
where $\epsilon = 2\sin^2\left( {\pi}/{m} \right)$ and $m$ is the number of macro-vertices.
\end{theo}
\begin{proof}
As mentioned in \cite{aarti}, the graph Laplacian in \eqref{laplacian} can be block diagonalized into $m$ blocks, each of size $2$. Following \cite[Eq.~11]{aarti}, we get characteristic polynomial corresponding to each block, $\mathcal{D}_{\ell}$, as
 $\mathscr{X}_{\mathcal{D}_{\ell}}(s)= s^{2}-(2+k)s+2\alpha_{\ell}, \;\forall \ell= \left\{1,\dots,m\right\}$, where $\alpha_{\ell}\coloneqq [1-\omega_{\ell}]/2$ is a complex number, with $\omega_{\ell}=e^{-\iota\frac{2\pi(\ell-1)}{m}}$. Therefore, the eigenvalues  of the graph Laplacian are evaluated to be
$\mu_{i_{1,2}}= \left[{(k+2) \pm \sqrt{(k+2)^2-8\alpha_{\ell}}}\right]/{2}$.
Expanding \eqref{char_ui}, and substituting $\mu_{i_{1,2}}$, we get the characteristic polynomial of the closed-loop system expressed as a product of quartic polynomials added to $-1$, which is given by
\begin{align*}\label{charpoly}
    \mathscr{X}(s) = -1+  \left[ s^{4}+2k_ds^{3} +s^{2}\left( k_d^2+\mathfrak{K} \right) +sk_d \mathfrak{K}+1\right]^m,
\end{align*}
where $\mathfrak{K} \coloneqq k+2$ and $m$ is the number of macro-vertices.
    To ensure that the matrix $\tilde{\mathcal{L}}$ has all its eigenvalues in the left half of the complex plane, it is sufficient to guarantee that the family of complex polynomial equations for $\ell=0,1,\dots,m-1$,
\begin{equation}\label{equation}
    s^{4}+2k_ds^{3} +s^{2}\left( k_d^2+\mathfrak{K} \right) +sk_d \mathfrak{K} +1-e^{ \iota\frac{2 \pi \ell}{m}}=0
\end{equation}
    does not have any roots in the open right half of the complex plane, i.e., for $s \in \mathbb{C}^+$. For $\ell =0$, \eqref{equation} boils down to a real polynomial irrespective of the number of macro-vertices. Applying the Routh stability criterion to the polynomial, for $\ell =0$,
    \begin{align*}
        s^{4}+2k_ds^{3} +s^{2}\left( k_d^2+\mathfrak{K} \right) +sk_d\mathfrak{K},
    \end{align*}
we get the bounds on $k$ and $k_d$ as given in  \eqref{1} - \eqref{2}.

To ensure that the family of polynomials corresponding to $\ell=1,\dots, m-1$ does not have any roots in the open right half of the complex plane, we pose this family of polynomials as interval polynomial given by 
\begin{equation}\label{interval polynomial}
    \mathcal{P}(s) = ( c_{0} + \iota  d_{0} ) +  k_d\mathfrak{K} s + \left( k_d^2+\mathfrak{K} \right) s^2 + 2k_d s^3   + s^4,
\end{equation}
where the constant complex coefficient lies in the interval $c_0 \in [\underline{c}_0, \bar{c}_0],~ d_0 \in [ \underline{d}_0, \bar{d}_0]$. The bounds of this intervals are set to $c_0 \in [2\sin^2\left( {\pi}/{m} \right), 2],~ d_0 \in [ -1, 1]$. This is clearly a sufficient condition, since we are considering an infinite family of polynomials to have roots in the open left half of the complex plane, though our problem requires only $(m-1)$ of them to be Hurwitz. Define $\epsilon \coloneqq 2\sin^2\left({\pi}/{m} \right)$.
The stability of this interval polynomial relies on the stability of the eight complex polynomials $K_1^+(s), K_2^+(s), K_3^+(s), K_4^+(s), K_1^-(s), K_2^-(s), K_3^-(s)$, and $K_4^-(s)$ as per Theorem \ref{kharitonov}. Since we have only one coefficient which belongs to a specified interval (all other coefficients are known exactly), our conditions essentially reduce to checking the stability of only four polynomials given by
  \begin{align*}
      K_1^+(s)= ( \epsilon - \iota ) +  k_d \mathfrak{K} s + \left( k_d^2+ \mathfrak{K} \right) s^2 + 2k_d s^3   + s^4,   \\
        K_2^+(s)= ( \epsilon + \iota ) +  k_d \mathfrak{K} s + \left( k_d^2+ \mathfrak{K} \right) s^2 + 2k_d s^3   + s^4, \\
        K_3^+(s)= ( 2 - \iota ) +  k_d \mathfrak{K} s + \left( k_d^2+ \mathfrak{K} \right) s^2 + 2k_d s^3   + s^4 ,  \\
        K_4^+(s)= ( 2 + \iota ) +  k_d \mathfrak{K} s + \left( k_d^2+ \mathfrak{K} \right) s^2 + 2k_d s^3   + s^4, 
   \end{align*}
where $\mathfrak{K}=k+2$, as before. Since the polynomials have complex coefficients, we adopt the generalized Routh stability criterion \cite{hastir2023generalized}. The necessary and sufficient condition for the stability of a complex polynomial such as 
$s^4 + a_1 s^3 + a_2 s^2 + a_3 s + (a_4 +\iota b_4)$ may be derived from \cite{hastir2023generalized} as $a_1 > 0, a_1^2 a_2 - a_1 a_3 =: \beta>0, \beta^2 a_3 - \beta a_1^3 a_4 - a_1^3 b_4^2 =: \gamma >0, \gamma^2 (a_1^2 a_4) + \beta (a_1^4 a_4 b_4)^2 >0.$ Note that the stability of the four polynomials may be guaranteed by ensuring the stability of polynomials $K_1^+(s)$ (same as $K_2^+(s)$) and $K_3^+(s)$ (same as $K_4^+(s)$) since the $b_4$ term in generalized Routh stability conditions appears in squared form. Applying the above conditions to the polynomial $K_1^+(s)$, we get the conditions given in \eqref{one} - \eqref{two} with $\epsilon = 2\sin^2\left({\pi}/{m} \right)$. Observe that the stability conditions for polynomials $K_3^+(s)$ and $K_4^+(s)$ are already incorporated in the conditions given in  \eqref{one} - \eqref{two}. Therefore, the conditions given in \eqref{condtheo} are sufficient in ensuring stability, and thus aid in determining the feasible region in the $ k$-$k_d$ plane that ensures the family of polynomials given in \eqref{equation}, for $\ell=0,1,\dots,m-1$, has all roots, apart from one at zero, in the open left half of the complex plane, thereby completing the proof.
\end{proof}

\begin{rmk}\label{k_vary}
    Theorem \ref{stability condition} shows that the matrix $\tilde{\mathcal{L}}$ is Hurwitz, even with a negative gain $k$, thereby permitting antagonistic interactions. However, as the number of macro-vertices increases, the tolerance to such antagonistic interactions decreases. Unlike a directed cycle with $N$ edges, which allows at most one negative edge weight \cite{de2023rendezvous}, our ring digraph with $3N/2$ edges can accommodate up to $N/2$ negative edge weights. This feature enables the control of the impact time even with fewer design parameters.
\end{rmk}

It follows directly from Theorem \ref{stability condition} that, for an appropriate selection of the gains $k$ and $k_d$ satisfying the conditions specified therein, the matrix $\tilde{\mathcal{L}}$ possesses $(2N-1)$ eigenvalues in the open left half of the complex plane. 

\subsection{Impact time and guidance design}
We now present the result that establishes sufficient conditions for the simultaneous interception of a maneuvering target by multiple pursuers whose interactions are captured by a ring digraph.
\begin{theo}
Consider multiple pursuers interacting over a ring digraph, with the time-to-go dynamics given in \eqref{tgo-matrix}. Suppose the gain conditions on $k$ and $k_d$ specified in Theorem \ref{stability condition} hold. Under the proposed aerodynamic deflection commands,
\begin{align}\label{commands}
  \nonumber  \delta_{c_i}^\star &= -\frac{b_{1_i}\left[\mathcal{F}_i + k_d(\dot{t}_{go_i} +1) +  \sum_{j=1}^n ({\mathcal{L}}_{ij} t_{go_j})\right]}{b_{1_i}^2 + b_{2_i}^2 \rho_i^2}, \\
\delta_{t_i}^\star &= -\frac{b_{2_i} \rho_i^2\left[\mathcal{F}_i + k_d(\dot{t}_{go_i} +1)+ \sum_{j=1}^n ({\mathcal{L}}_{ij} t_{go_j})\right]}{b_{1_i}^2 + b_{2_i}^2 \rho_i^2},
\end{align}
with $\rho_i >0$, the pursuers simultaneously intercept the maneuvering target, and the resulting common impact time is given by
    \begin{align}
 \nonumber \mathcal{T}^d=&  \frac{1}{m(2+k)}\left[\sum_{i=1}^{N} t_{go_i}(0)+k\sum_{i=1}^{{N}/{2}} t_{go_{2i}}(0)\right.\\
   &\left.+\frac{1}{k_d}\left(\sum_{i=1}^{N} \dot{t}_{go_i}(0)+k\sum_{i=1}^{{N}/{2}} \dot{t}_{go_{2i}}(0) \right)+ \frac{(2+k)m}{k_d}\right].\label{final time}
\end{align}
\end{theo}
\begin{proof}
Let the impact time error for $i^{\text{th}}$ pursuer be $e_i(t)= t_{go_i} - t_{go}^d,~ t_{go}^d = \mathcal{T}^d -t_i,~\forall i$, where $t_i$ and $\mathcal{T}^d$ denote the time elapsed since launch, and desired impact time of $i^{\text{th}}$ pursuer, respectively. Differentiating the impact time error with respect to time, we get $\dot{e}_i(t) = 1 + \dot{t}_{go_i}$, since for fixed desired interception time, $\dot{t}_{go}^d=-1$. Similarly, we get $\ddot{e}_i(t) =\ddot{t}_{go_i}$ and hence $\ddot{\mathbf{e}}(t) =\ddot{\mathbf{t}}_{go}$. From \eqref{tgo-matrix}, $\ddot{\mathbf{e}}(t) =\ddot{\mathbf{t}}_{go} = -\mathcal{L}{\mathbf{t}}_{go} -k_d \dot{\mathbf{t}}_{go} -k_d \mathbb{1}_N$. Further, after algebraic manipulations, the error dynamics can be written in matrix form as
\begin{equation}\label{error-tgo-matrix}
    \begin{bmatrix}
 \dot{\mathbf{e}}\\
\ddot{\mathbf{e}}
\end{bmatrix}=\underbrace{ \begin{bmatrix}
\mathbb{0}_{N \times N} & I_N \\
 -\mathcal{L}&  -k_d I_N
\end{bmatrix}}_{\tilde{\mathcal{L}}}\begin{bmatrix}\mathbf{e} \\
\dot{\mathbf{e}}
\end{bmatrix},
\end{equation}
where $\mathbf{e} \coloneqq \begin{bmatrix}
   e_1& e_2& \cdots &e_N
\end{bmatrix}^T$. It was established in Theorem \ref{stability condition} that the matrix $\tilde{\mathcal{L}}$ has one zero eigenvalue and all the nonzero eigenvalues are in the left half-plane subject to the conditions on the gains $k$ and $k_d$ as per \eqref{condtheo}.
 Let $w^T$ and $\eta$ denote the left and right eigenvectors corresponding to the zero eigenvalue of $\tilde{\mathcal{L}}$. Observe that the left eigenvector, $w^T$, is given by $w^T =[w_1^T~w_2^T] \coloneqq\begin{bmatrix}{1 \quad \hat{\mathfrak{K}} \quad \cdots   \quad 1 \quad \hat{\mathfrak{K}}} ~  \dfrac{1}{k_d} \quad \dfrac{\hat{\mathfrak{K}}}{k_d}  \quad \cdots \quad \dfrac{1}{k_d} \quad \dfrac{\hat{\mathfrak{K}}}{k_d}\end{bmatrix}$ 
and the right eigenvector is given by $\eta=\begin{bmatrix}
\mathbb{1}_N^{T} & \mathbb{0}_N^{T}
\end{bmatrix}^{T}$, where $\hat{\mathfrak{K}}= 1+k$. It was established in \cite{aarti_salvo} that the dynamics in \eqref{error-tgo-matrix} achieves positional consensus with zero velocity, if all non-zero eigenvalues of $\tilde{\mathcal{L}}$ are located in the left half of the complex plane. This implies $\begin{bmatrix}
    \mathbf{e}(t) \\ \dot{\mathbf{e}}(t)
\end{bmatrix} \to \begin{bmatrix}
    \mathfrak{c} \mathbb{1}_{N} \\ \mathbb{0}_N
\end{bmatrix}$ as $t$ grows large. Observe that $\mathfrak{c}$ denotes a constant that depends on the initial states.
This indicates that the time-to-go error remains bounded as $t$ grows large. From the initial engagement, we have $e_i(0) = t_{go_i}(0)-\mathcal{T}^d$ and $\dot{e}_i(0) = \dot{t}_{go_i}(0) +1$, where $t_{go_i}(0)$ and $\dot{t}_{go_i}(0)$ are the initial time-to-go value and its rate. Therefore, for all the pursuers, we have $\mathbf{e}(0) = \mathbf{t}_{go}(0) -\mathbb{1}_N\cdot \mathcal{T}^d $ and $\dot{\mathbf{e}}(0) = \dot{\mathbf{t}}_{go}(0) +\mathbb{1}_N $. Observe that 
\begin{align*}
    w^T\begin{bmatrix}
    \dot{\mathbf{e}} \\ \ddot{\mathbf{e}}
\end{bmatrix} =0~\implies w^T\begin{bmatrix}
    \mathbf{e} \\ \dot{\mathbf{e}}
\end{bmatrix} =w^T\begin{bmatrix}
    \mathbf{e}(0) \\ \dot{\mathbf{e}}(0)
\end{bmatrix}.
\end{align*}
Therefore, 
\begin{align*}
    \mathfrak{c} w^T \begin{bmatrix}
    \mathbb{1}_{N} \\ \mathbb{0}_N
\end{bmatrix} &=w^T\begin{bmatrix}
    \mathbf{e}(0) \\ \dot{\mathbf{e}}(0)
\end{bmatrix} = w^T \begin{bmatrix} 
\mathbf{t}_{go}(0) -\mathbb{1}_N\cdot \mathcal{T}^d \\ \dot{\mathbf{t}}_{go}(0) +\mathbb{1}_N
\end{bmatrix},\\
\implies \mathfrak{c} w_1^T \mathbb{1}_N &=w^T \begin{bmatrix} 
\mathbf{t}_{go}(0) -\mathbb{1}_N\cdot \mathcal{T}^d \\ \dot{\mathbf{t}}_{go} (0)+\mathbb{1}_N
\end{bmatrix}.
\end{align*}
Therefore, by expanding $w_1^T \mathbb{1}_N$, we get
\begin{align*}
  \mathfrak{c}= \frac{1}{m(2+k)}  w^T \begin{bmatrix} 
\mathbf{t}_{go}(0) -\mathbb{1}_N\cdot \mathcal{T}^d \\ \dot{\mathbf{t}}_{go}(0) +\mathbb{1}_N
\end{bmatrix}.   
\end{align*}
Since we want $\mathbf{e} \to 0$, that is, $\mathbf{t}_{go}=\mathbf{t}_{go}^d$, we need a suitable $\mathcal{T}^d$ such that the error converges to zero. From the equation above, setting $\mathfrak{c}=0$ and expanding $w^T$, yields the common impact time given in \eqref{final time}.
With the suitable choice of $\mathcal{T}^d$ given in \eqref{final time}, the error dynamics converge asymptotically to zero, that is, $e_i=t_{go_i}-\mathcal{T}^d +t_i =0,~ \forall i$. This indicates that the estimated time-to-go values satisfy $t_{go_i}=\mathcal{T}^d - t_i$ for all pursuers. Hence, all pursuers achieve the same time-to-go values, with the same impact time $\mathcal{T}^d$. This ensures simultaneous interception of the target by all pursuers. Leveraging the control allocation framework introduced in \cite{kumar2020cooperative}, the aerodynamic surface deflection commands for a given pursuer are designed as in \eqref{commands}.
The weighting parameter $\rho_i$ allows for efficient use of both control surface deflections. With these control deflection commands, the pursuers simultaneously intercept the maneuvering target while adhering to the conditions on the gains $k$ and $k_d$ as per Theorem \ref{stability condition}.
\end{proof}
From \eqref{final time}, it is evident that the choice of gains $k$ and $k_d$ values plays a vital role in deciding the final interception time, irrespective of initial time-to-go values.

\begin{rmk}
  A potential singularity in the control-deflection commands \eqref{commands} arises when $b_{1_i}^2 + b_{2_i}^2 \rho_i^2 = 0 \iff V_{\theta_i}=0$. Differentiating $V_{\theta_i}$ with respect to time to obtain $\dot{V}_{\theta_i}$, when $V_{\theta_i}=0$, yields $\dot{V}_{\theta_i}= a_t \cos(\gamma_t-\theta_i) - a_i \cos(\gamma_i-\theta_i)$. The derivative $\dot{V}_{\theta_i}$ may vanish, for instance, when both $\gamma_i-\theta_i=\pi/2$ and $\gamma_t-\theta_i=\pi/2$. Nevertheless, under these conditions, we have $V_{\theta_i}\neq 0$ since by assumption $V_t \le V_i$. Consequently, $\dot{V}_{\theta_i}\neq 0$ whenever $V_{\theta_i}=0$. This establishes that $V_{\theta_i}=0$ is not an invariant manifold of the system. This indicates that the trajectory never gets trapped at this potential singular point.
\end{rmk}

\begin{rmk}
    The surface deflection commands are governed by the control gains ($k$ and $k_d$). These parameters shape the control surfaces' profile during interception. Notably, in contrast to \cite{sinha2025consensus}, tuning only $k$ and $k_d$ is sufficient to ensure that $\tilde{\mathcal{L}}$ has one eigenvalue at $0$ and the rest in open left half-plane, and consensus on a common interception time occurs among all pursuers. Thus, the overall interception performance, including convergence rate and the impact time, can be effectively regulated without requiring additional control parameters.
\end{rmk}

\subsection{Sensitivity analysis}
Controllers are designed to ensure desired performance despite uncertainties in system parameters. However, small perturbations in control gains themselves may cause loss of stability/consensus \cite{keel2002robust}. Hence, it is important to analyze how variations in control parameters affect the system performance and consensus of time-to-go values. In particular, we focus on how such variations influence the common interception time, noting that each pursuer’s time-to-go rate remains near $-1+|\mathfrak{o}|$, where $|\mathfrak{o}|$ represents the maximal deviation, across all the pursuers, from the nominal value $-1$. Under such a setting, we have
\begin{align*}
     \mathcal{T}^d \approx & \frac{\sum_{i=1}^{N} t_{go_i}(0)+k\sum_{i=1}^{{N}/{2}} t_{go_{2i}}(0)}{ m(2+k)} \\
     &+\frac{\dfrac{1}{k_d}\left[ N(-1+|\mathfrak{o}|)+k \frac{N}{2}(-1+|\mathfrak{o}|) \right] +\frac{(2+k)m}{k_d}}{ m(2+k)}.
\end{align*}
This can be further simplified as
\begin{align*}
    \mathcal{T}^d \approx \frac{ \sum_{i=1}^{N} t_{go_i}(0)+k\sum_{i=1}^{{N}/{2}} t_{go_{2i}}(0) + \frac{|\mathfrak{o}|}{k_d} \left(m(2+k) \right) }{ m(2+k)},
\end{align*}
since $N=2m$ from the construction of the network. 
For higher values of $k_d$, $\mathcal{T}^d$ can be further approximated as
\begin{align}\label{approx}
    \mathcal{T}^d &\approx \frac{
  \begin{array}{c}
    \sum_{i=1}^{N} t_{go_i}(0)+k\sum_{i=1}^{\frac{N}{2}} t_{go_{2i}}(0) 
  \end{array}
}{
 m(2+k)
}.
\end{align}
We may now analyze the sensitivity of interception time to changes in gain $k$, as $k$ allows for negative values, using the approximate expression in \eqref{approx}. The sensitivity function for the interception time, with respect to changes in $k$, is given by 
\begin{align*}
    \mathcal{S}_k^{\mathcal{T}^d} = \frac{\partial \mathcal{T}^d}{\partial k} \frac{k}{\mathcal{T}^d}.
\end{align*}
The partial derivatives are evaluated to be
\begin{align*}
    \frac{\partial \mathcal{T}^d}{\partial k} = \frac{S}{m(2+k)} - \frac{R+kS}{m(2+k)^2},
\end{align*}
where $R \coloneqq \sum_{i=1}^{N} t_{go_i}(0)$ and $S \coloneqq \sum_{i=1}^{\frac{N}{2}} t_{go_{2i}}(0)$. Substituting for $\mathcal{T}^d$, the sensitivity function can be written as
\begin{align*}
    \mathcal{S}_k^{\mathcal{T}^d} = \left( \frac{S}{m(2+k)} - \frac{R+kS}{m(2+k)^2}\right) \frac{k}{\mathcal{T}^d}.
\end{align*} 
Consequently, we have the following:
\begin{align*}
    \mathcal{S}_k^{\mathcal{T}^d} = k \left( \frac{1}{k + ({R}/{S})} - \frac{1}{2+k}\right).
\end{align*} 
Observe that if the cumulative initial time-to-go of all pursuers is twice that of the cumulative initial time-to-go of even-indexed pursuers (this is likely if the initial launch conditions are more or less similar for all pursuers), then $R \approx 2S$. This implies that the interception time is insensitive to changes in $k$, for higher values of $k_d$. 

On the other hand, let us investigate the range of $k$ for which the final interception time becomes sensitive to changes in $k$. To evaluate this, we look at
\begin{align}
    \nabla_k \mathcal{S}_k^{\mathcal{T}^d}= \frac{1}{k+\zeta} -\frac{k}{(k+\zeta)^2} -\frac{1}{k+2} + \frac{k}{(k+2)^2} ,
\end{align}
where $\zeta\coloneqq  R/S$ and $\nabla_k\coloneqq \frac{\partial}{\partial k}$. Note that since $R,S>0$, $\zeta>0$ as well. The points where $\nabla _k\mathcal{S}_k^{\mathcal{T}^d}=0$ are evaluated to be $k= \pm \sqrt{2\zeta}$ for $\zeta \neq 2$. To characterize the most/least sensitive gain, we look at $\nabla_k^2 \mathcal{S}_k^{\mathcal{T}^d}$ for both the stationary points, which is given by
\begin{align}\label{second derivative}
\nabla_k^2 \mathcal{S}_k^{\mathcal{T}^d}=
    \begin{cases}
        \dfrac{-2\zeta(\sqrt{2 \zeta}+2)^3 + 4(\sqrt{2 \zeta} + \zeta)^3 }{(\sqrt{2 \zeta}+2)^3(\sqrt{2 \zeta} + \zeta)^3}, ~k = \sqrt{2\zeta}.\\ 
        \dfrac{2\zeta(\sqrt{2 \zeta}-2)^3 -  4(\sqrt{2 \zeta} - \zeta)^3}{(\sqrt{2 \zeta}-2)^3(\sqrt{2 \zeta} -\zeta)^3}, ~k = -\sqrt{2\zeta}.
    \end{cases}
\end{align}

\begin{figure}
    \centering
    \subfloat[$\nabla_k^2 \mathcal{S}_k^{\mathcal{T}^d}$ vs $\zeta$ for $k= \sqrt{2 \zeta}$.]{%
        \includegraphics[width=0.46\linewidth]{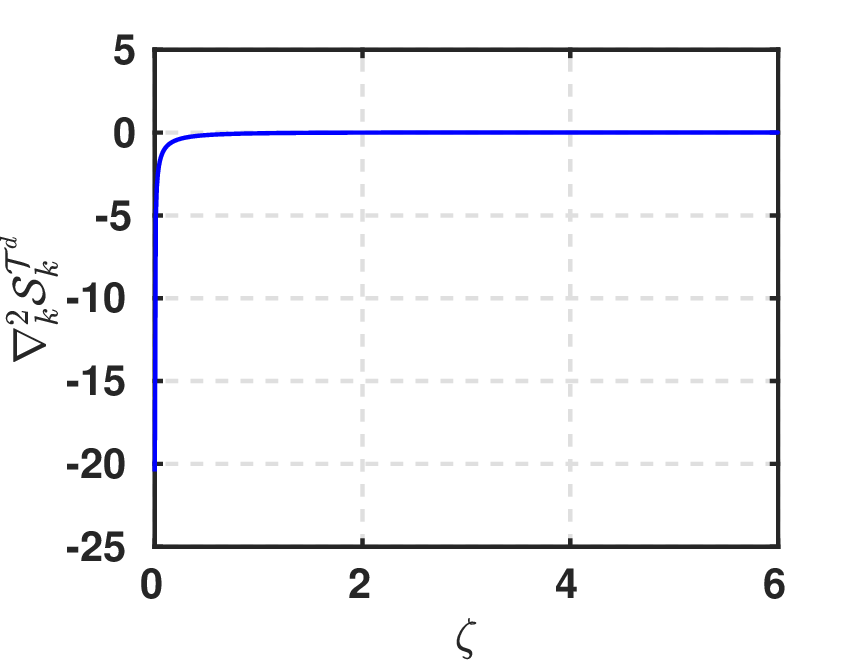}%
        \label{sensitivity1}
    }\hfill
    \subfloat[$\nabla_k^2 \mathcal{S}_k^{\mathcal{T}^d}$ vs $\zeta$ for $k=- \sqrt{2 \zeta}$.]{%
        \includegraphics[width=0.48\linewidth]{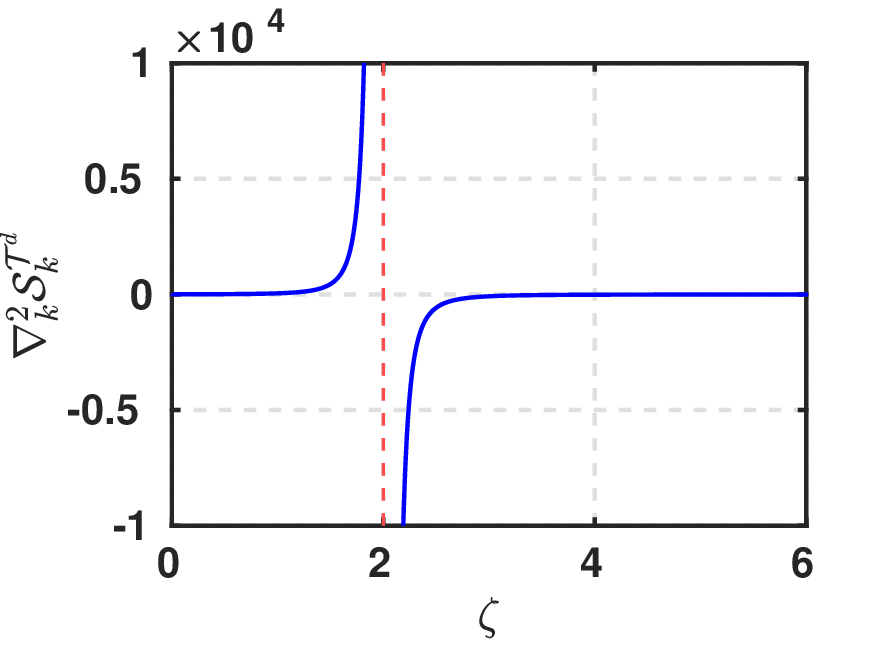}%
        \label{sensitivity2}
    }
    \caption{$\nabla_k^2 \mathcal{S}_k^{\mathcal{T}^d}$ vs $\zeta$.}
    \label{fig:fourfigs}
\end{figure}
\begin{figure}
    \centering
    \includegraphics[width=0.5\linewidth]{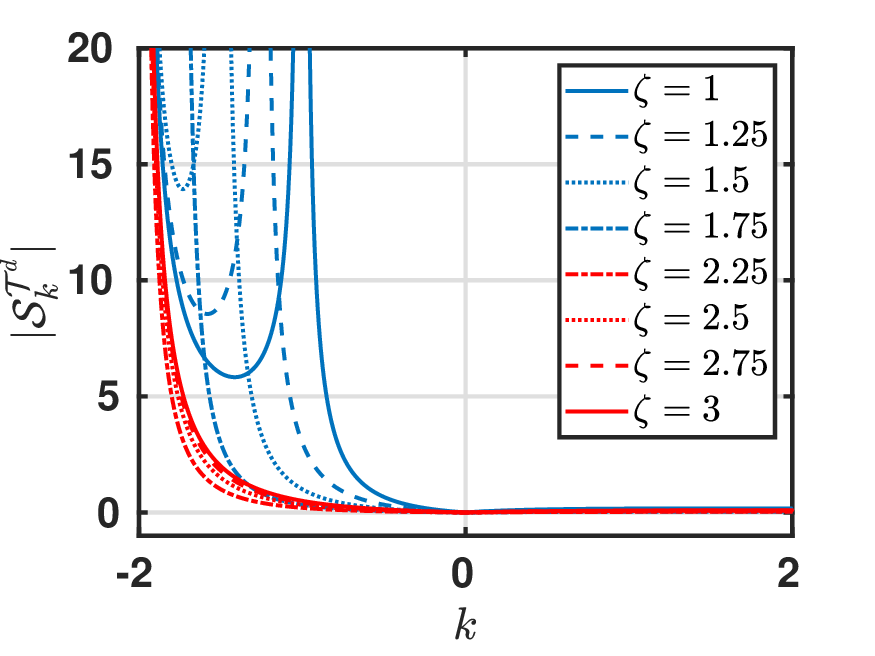}
    \caption{$| \mathcal{S}_k^{\mathcal{T}^d}|$ vs $k$ for different $\zeta$.}
    \label{sensitive}
\end{figure}

Figures \ref{sensitivity1}, and \ref{sensitivity2} depict the dependence of $\nabla_k^2 \mathcal{S}_k^{\mathcal{T}^d}$ on parameter $\zeta$ for the two stationary points. From Fig.~\ref{sensitivity1}, for $k= \sqrt{2 \zeta}$, it can be observed that $\nabla_k^2 \mathcal{S}_k^{\mathcal{T}^d}<0$ for $\zeta<2$. For $\zeta \ge 2$, $\nabla_k^2 \mathcal{S}_k^{\mathcal{T}^d} \approx 0$. 
Similarly, for $k= -\sqrt{2 \zeta}$, we observe that, for any value of $\zeta$, the gain $k$ would be negative, which may not be feasible for consensus as per Theorem \ref{stability condition}. Therefore, taking consensus into consideration, $k= \sqrt{2\zeta}$ is the feasible stationary point. Hence, we can conclude from \eqref{second derivative} that $\nabla_k^2 \mathcal{S}_k^{\mathcal{T}^d} <0$. This holds because, by definition, the parameter $\zeta$ is always greater than one. Therefore, we can conclude that the sensitivity function is more sensitive to changes in $k$ when $\zeta \neq 2$. To determine the values of $k$ that are more sensitive for a given $\zeta$ is more crucial. The plots of the absolute values of the sensitivity function for different values of $\zeta$ are shown in Fig.~\ref{sensitive}.
It is observed that the final interception time is more sensitive to $k$ for $k<0$, across different choices of $\zeta$ (i.e., initial conditions). Note that $k\not\le -2$ for consensus. On the other hand, for $k>0$, $\mathcal{T}^d$ is not too sensitive to variations in $k$, for higher values of $k_d$ (i.e., for higher damping). 

Next, we illustrate the sensitivity of the final interception time to changes in control gain $k$, by the following numerical example.
\begin{example}
     Consider six pursuers over a ring digraph, each moving at $V=200$ m/s, with LOS angles as $30^{\circ},~150^{\circ},~-30^{\circ}, ~210^{\circ},~45^{\circ},~25^{\circ}$. Initial flight path angles are $60^\circ, 170^\circ, 0^\circ, 250^\circ, 90^\circ, 60^\circ$, and relative distances are $8195, 9366, 8585, 9756, 8976, 10146$ m. All other parameters are chosen as per \cite{idan2007integrated}. The initial time-to-go estimates are $75.70, 73.44, 39.65, 58.99, 101.55, 91.26$s, giving $\zeta=1.97$. For negative gains, $\mathcal{T}^d = 73.3556$ s for $k=-0.1$ and $\mathcal{T}^d = 64.8125$ s for $k=-1$, which yields  
\begin{align*}
\frac{\Delta \mathcal{T}^d /\mathcal{T}^d}{\Delta k/k} = \frac{(\mathcal{T}^d(-1) -\mathcal{T}^d(-0.1))/\mathcal{T}^d(-0.1)}{(-1 -(-0.1))/(-0.1)} = -0.0129.
\end{align*}  
For positive gains, $\mathcal{T}^d = 73.8095$ s for $k=1$ and $\mathcal{T}^d = 74.5197$ s for $k=50$, which leads to  
\begin{align*}
\frac{\Delta \mathcal{T}^d /\mathcal{T}^d}{\Delta k/k} = \frac{(\mathcal{T}^d(50) -\mathcal{T}^d(1))/\mathcal{T}^d(1)}{(50 -1)/1} = 0.0002.
\end{align*}   

The fractional change in final interception time is larger when $k$ changes from $-0.1$ to $-1$ than from $1$ to $50$ (Fig. \ref{sensitive}), showing higher sensitivity to changes in negative gains. Thus, a small adjustment in $k$ for $k<0$ can alter interception time, while a much larger change in $k$ would be needed to effect a similar change in interception time when $k>0$. Tuning $k$ in the negative range is therefore more effective in altering the common interception time.
\end{example}

\section{SIMULATION STUDIES}
\begin{figure}
    \centering
\includegraphics[width=0.35\linewidth]{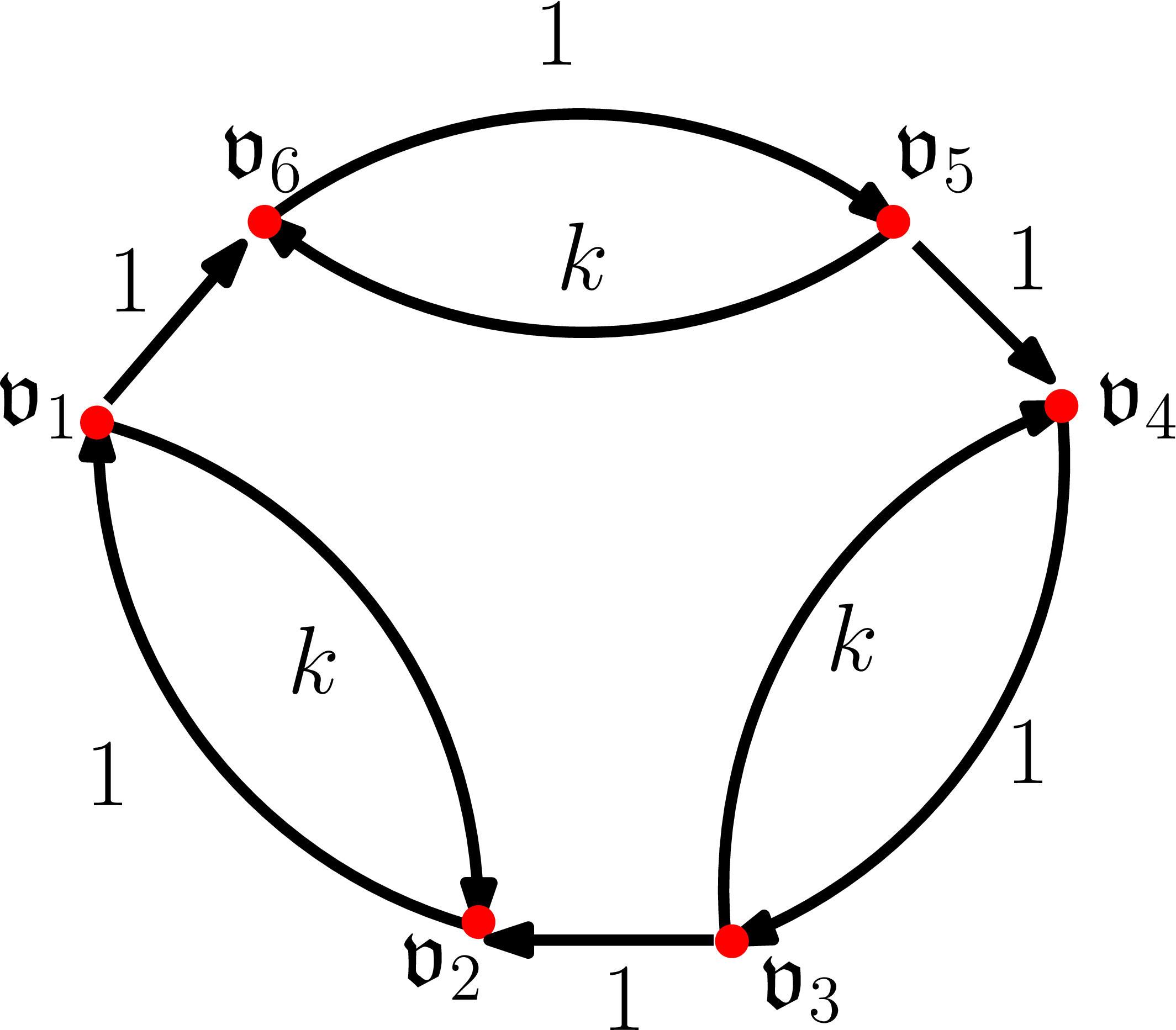}
    \caption{Ring digraph, $m=3$.}
    \label{ring digraph n=6}
\end{figure}

In this section, we evaluate the performance of the proposed guidance strategy for the pursuers interacting over ring digraphs as shown in Fig.~\ref{ring digraph n=6}. The speed of each pursuer is $300$ m/s. The canard and tail surface deflection magnitudes are restricted to $40^{\circ}$. The lift and moment coefficients are chosen to be the same as those in \cite{idan2007integrated}, and are given by $L_{\alpha_i} =1110,~ L_{\delta_{c_i}}= 40,~ L_{\delta_{t_i}}= 40$, $M_{\alpha_i} =-100,~ M_{\delta_{c_i}}= 80,~ M_{\delta_{t_i}}= -80,~M_{q_i}=-5$. The time constants for actuator dynamics are considered as $\tau_{c_i}=0.05$ s and $\tau_{t_i}=0.1$ s, respectively.
\subsection{Simultaneous interception of a constant speed target}

Initially, the relative distance of each pursuer from the target is $10$ km. The LOS angles for pursuers are given by $30^{\circ},~150^{\circ},~-30^{\circ}, ~210^{\circ},~45^{\circ},~25^{\circ}$, and they are launched at flight path angles of $0^{\circ},~170^{\circ},~0^{\circ},~250^{\circ},~90^{\circ},~60^{\circ}$, respectively. We choose $\rho_i=1$ in \eqref{commands}, considering equal capabilities of both canard and tail surface deflections. The target is assumed to be moving with a speed of $200$  m/s and at a constant flight path angle of $60^{\circ}$.
The value of $k$ is $k=3$, while $k_d=0.8$ (satisfying the conditions as per Theorem \ref{stability condition}).

\begin{figure}[t]
    \centering
    \subfloat[Trajectories of pursuers.]{%
        \includegraphics[width=0.48\linewidth]{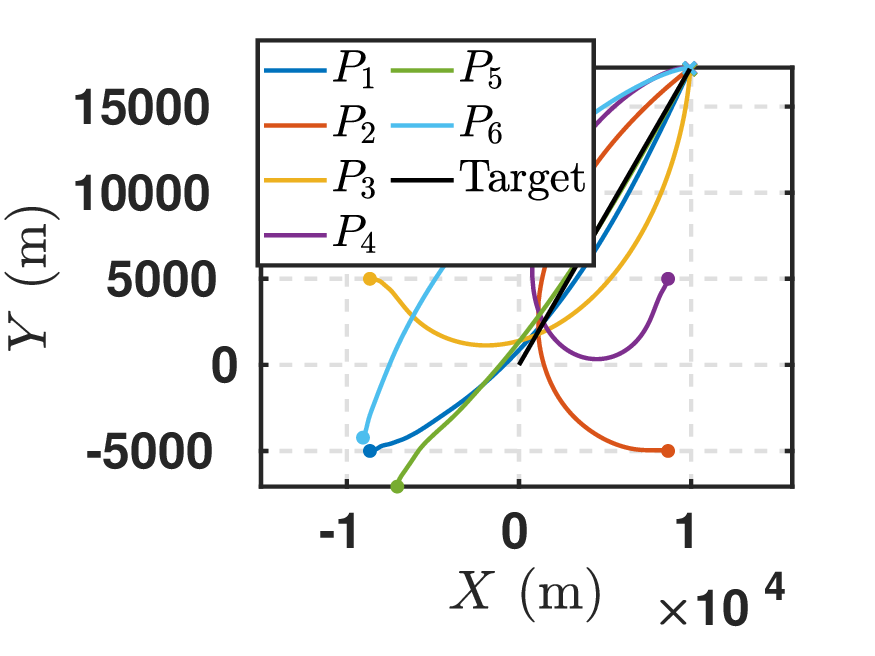}%
        \label{xy}
    }\hfill
    \subfloat[Time-to-go estimate.]{%
        \includegraphics[width=0.48\linewidth]{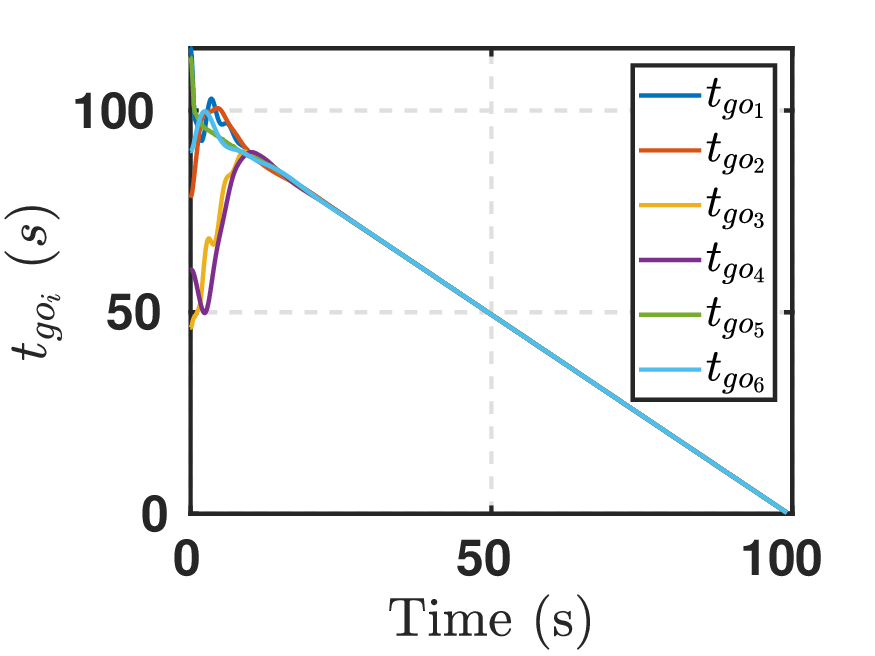}%
        \label{Time-to-go}
    }\\
    \subfloat[Lateral acceleration and $\sigma_i$.]{%
        \includegraphics[width=0.48\linewidth]{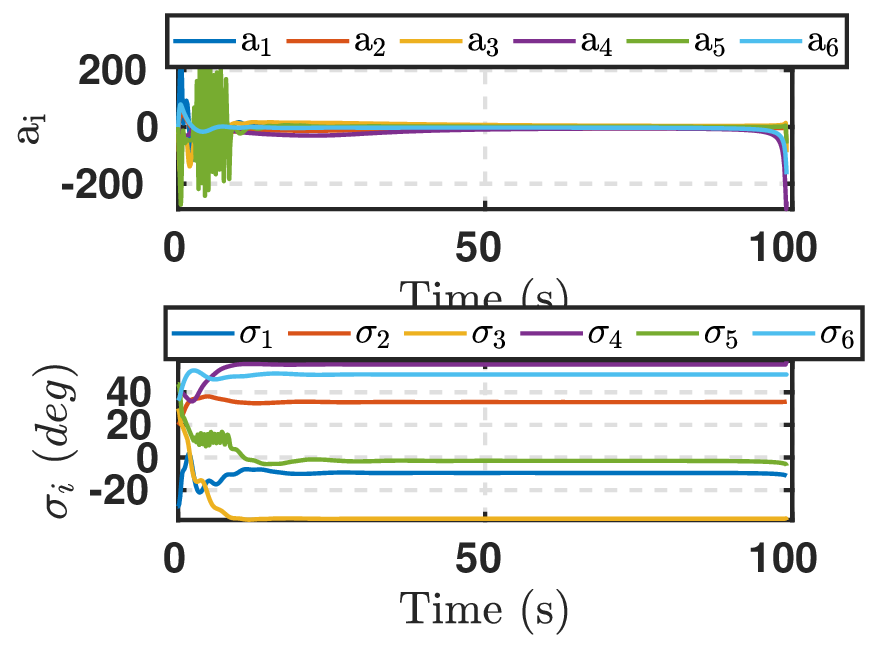}%
        \label{a_sigma}
    }\hfill
    \subfloat[Control surface deflections.]{%
        \includegraphics[width=0.48\linewidth]{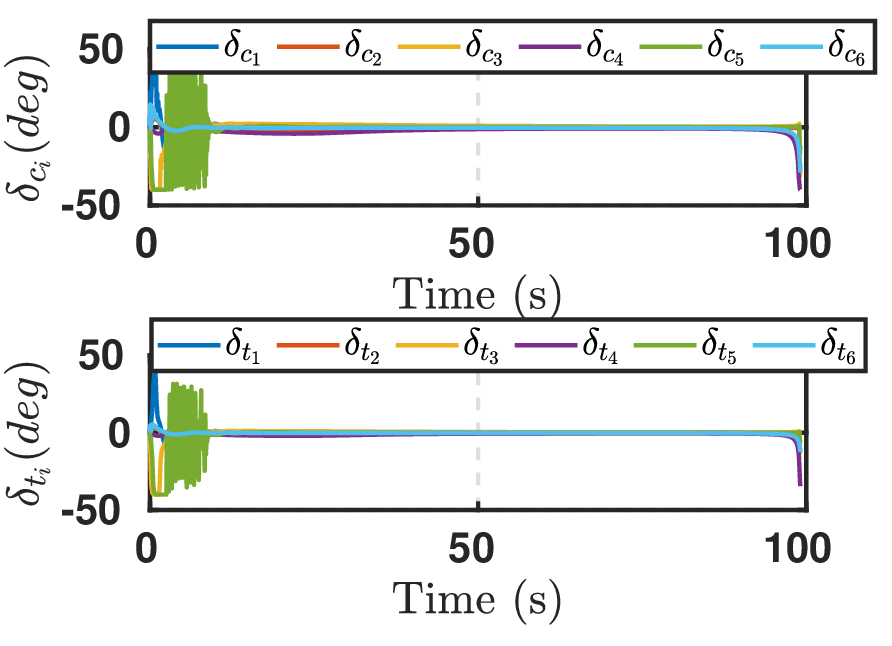}%
        \label{deflections}
    }
    \caption{Performance of cooperative pursuers over $\mathcal{G}_{3,2}$ against a constant speed target.}
    \label{fig:fourfigs}
\end{figure}

Figure \ref{xy} illustrates the trajectories of the pursuers intercepting the constant speed target simultaneously. It is evident from Fig.~\ref{xy} that all pursuers converge to the target position simultaneously, confirming the achievement of a coordinated interception. The time-to-go profiles depicted in Fig.~\ref{Time-to-go} further indicate that the pursuers reach a consensus on their time-to-go estimates. Figure \ref{a_sigma} shows the evolution of the lateral acceleration and lead angle of the pursuers over the course of the engagement, demonstrating coordinated motion without abrupt variations and thus substantiating both the effectiveness and stability of the proposed guidance strategy. Figure \ref{deflections} depicts the corresponding canard and tail deflections. Both surface deflections remain within acceptable bounds, indicating stable dynamics and desirable control performance throughout the engagement.

\begin{figure}[t]
    \centering
    \subfloat[Trajectories of pursuers.]{%
        \includegraphics[width=0.48\linewidth]{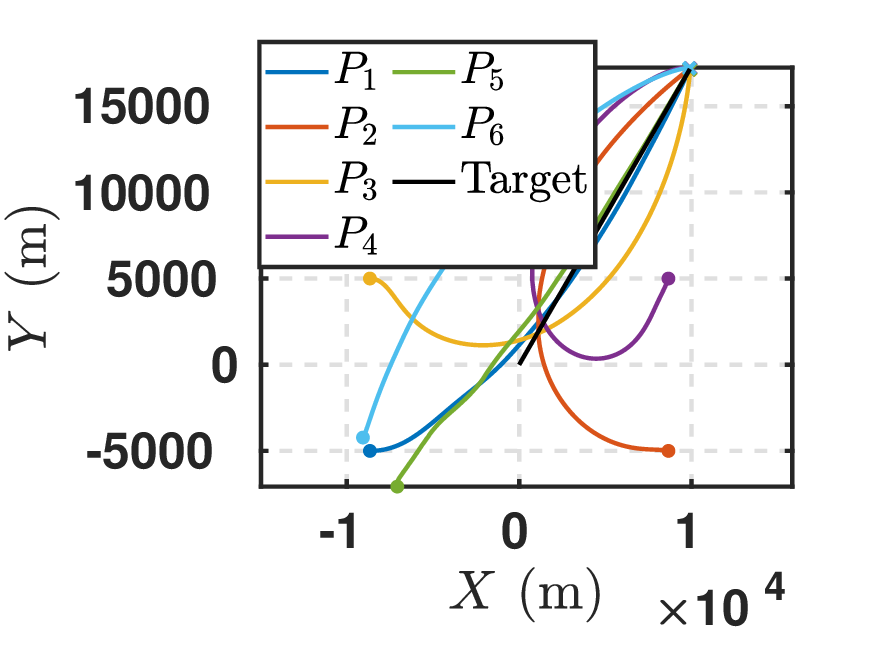}%
        \label{xy_pos_k_neg}
    }\hfill
    \subfloat[Time-to-go estimate.]{%
        \includegraphics[width=0.48\linewidth]{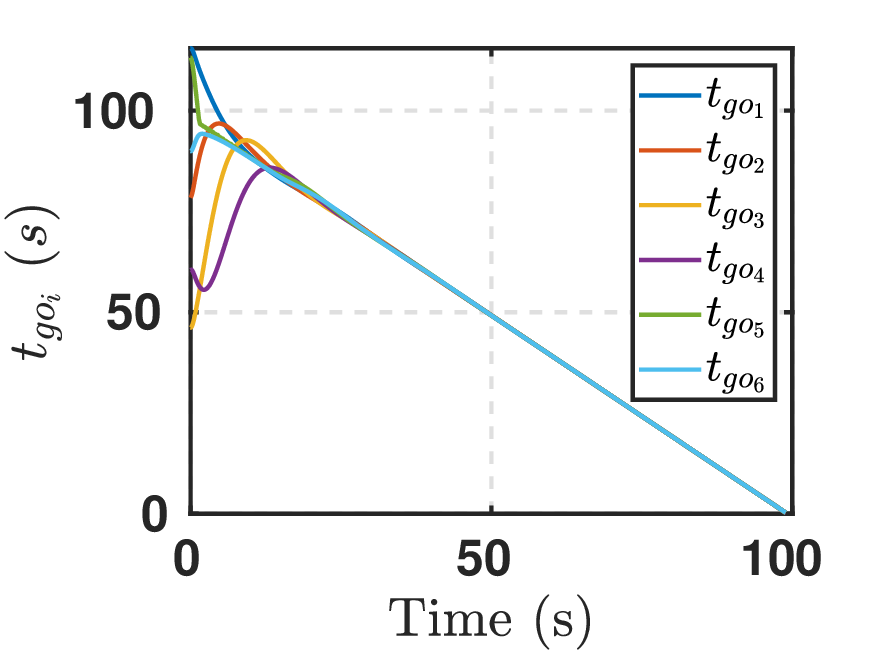}%
        \label{tgo_k_neg}
    }\\
    \subfloat[Lateral acceleration and $\sigma_i$.]{%
        \includegraphics[width=0.48\linewidth]{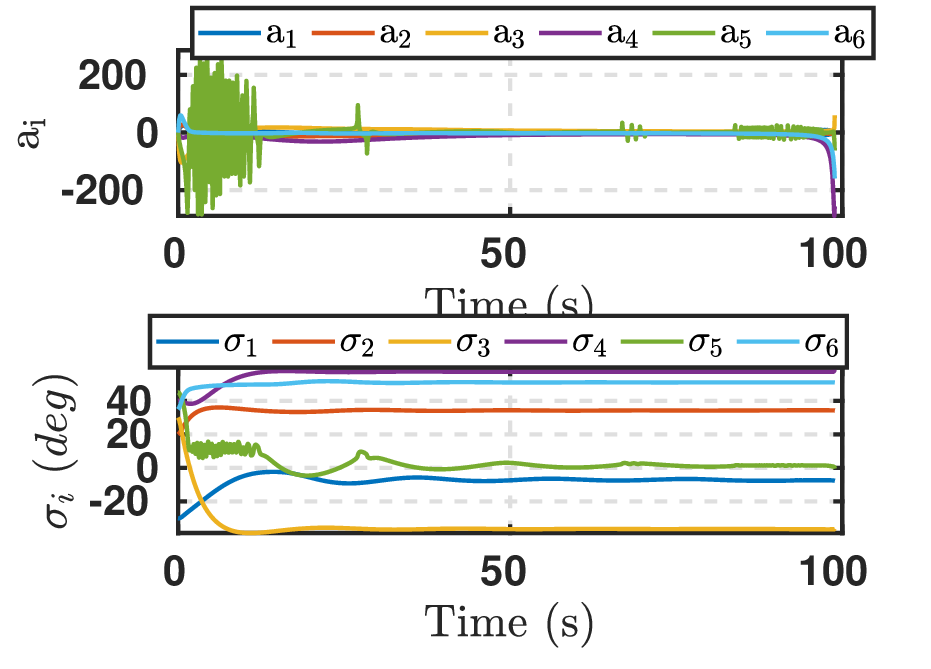}%
        \label{a_sigma_k_neg}
    }\hfill
    \subfloat[Control surface deflections.]{%
        \includegraphics[width=0.48\linewidth]{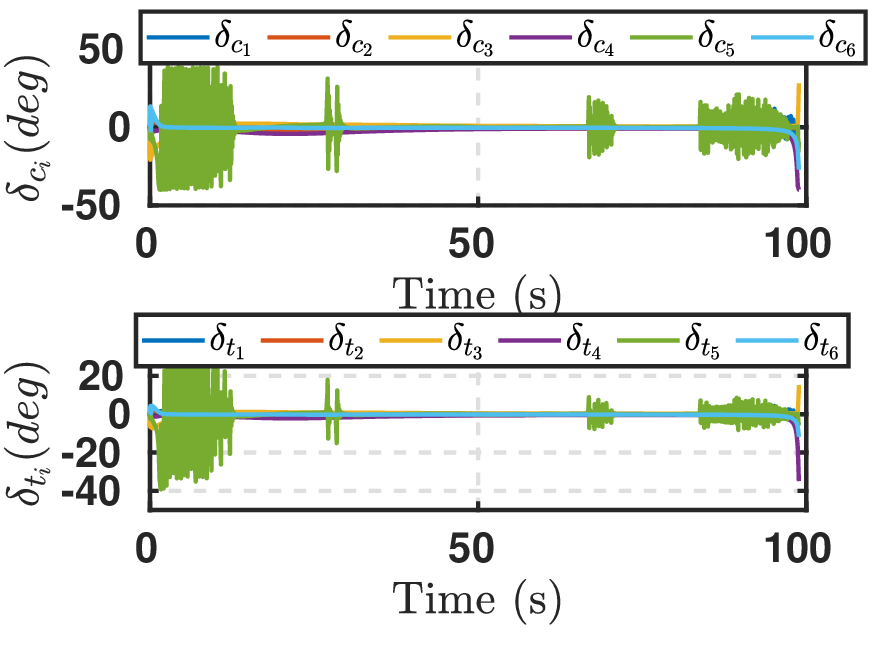}%
        \label{deflection_k_neg}
    }
    \caption{Performance of cooperative pursuers over $\mathcal{G}_{3,2}$ against a constant speed target when $k=-0.3$.}
    \label{fig:fourfigs}
\end{figure}

For $k = -0.3$ and $k_d = 3.35$, which still lie within the prescribed margins as per \eqref{stability condition}, and under the same initial conditions, the pursuers’ trajectories depicted in Fig.~\ref{xy_pos_k_neg} demonstrate a successful simultaneous target interception. The time-to-go histories in Fig.~\ref{tgo_k_neg} further demonstrate convergence to a common value, indicating consensus among the interceptors' time-to-go estimates. Moreover, the lateral accelerations and look angles (Fig. \ref{a_sigma_k_neg}), as well as the control surface deflections (Fig.~\ref{deflection_k_neg}), remain within their respective admissible bounds, thereby guaranteeing dynamically stable behavior and satisfactory control performance.

\subsection{Simultaneous interception of a maneuvering target}

Initially, the relative distance between each pursuer and the target is set to $10$ km. The corresponding LOS angles are specified as $35^{\circ},~25^{\circ},~20^{\circ},~30^{\circ},~10^{\circ},~15^{\circ}$. The pursuers are launched with initial flight path angles of $0^{\circ},~10^{\circ},~30^{\circ},~10^{\circ},~15^{\circ},~20^{\circ}$, respectively. The parameter $\rho_i$ in \eqref{commands} is chosen as $\rho_i = 1$, reflecting the assumption of identical effectiveness of canard and tail deflection control inputs. The target's initial flight path angle is set to $60^{\circ}$. The pursuers are moving at $300$ m/s, while the target is moving at $200$ m/s. The target is assumed to execute a constant acceleration maneuver with a magnitude of $8$ $\mathrm{m/s^2}$. The control gain is selected as $k = 2$, while the damping gain is chosen as $k_d = 0.8$, which satisfies the conditions established in Theorem \ref{stability condition}.

\begin{figure}[t]
    \centering
    \subfloat[Trajectories of pursuers.]{%
        \includegraphics[width=0.48\linewidth]{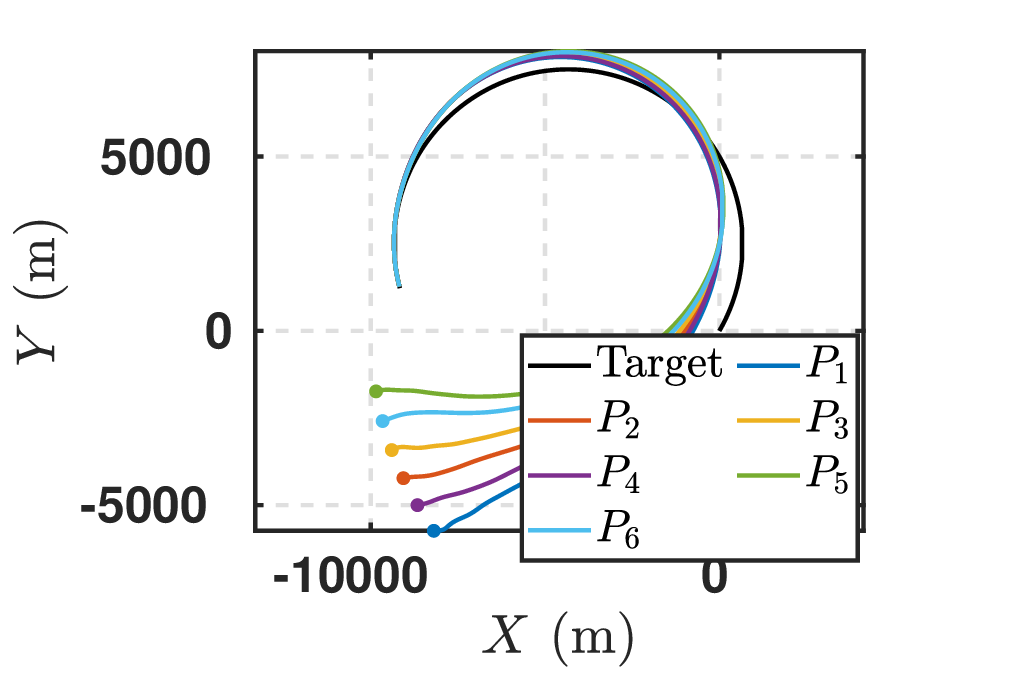}%
        \label{xy_pos_man}
    }\hfill
    \subfloat[Time-to-go estimate.]{%
        \includegraphics[width=0.48\linewidth]{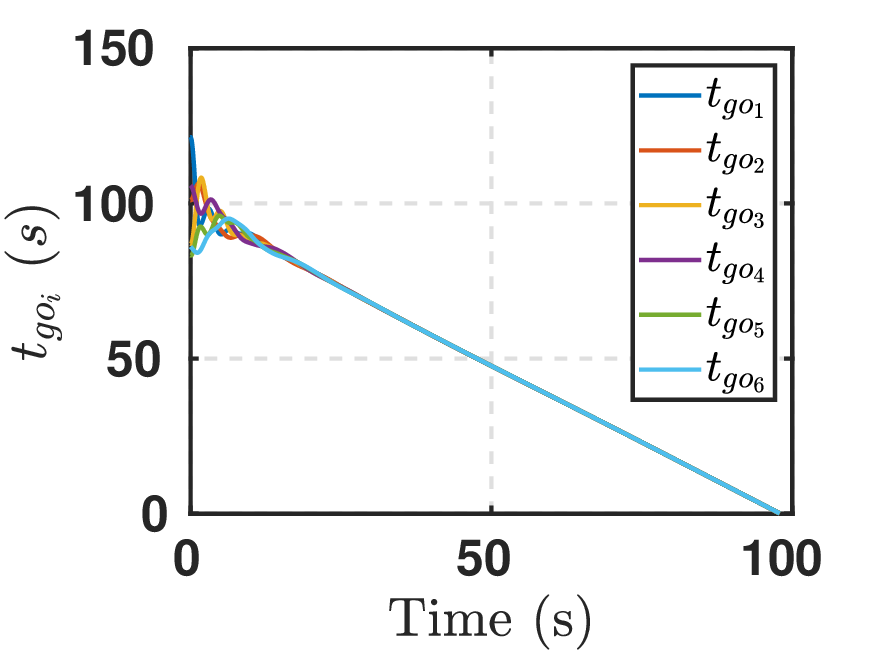}%
        \label{tgo_man}
    }\\
    \subfloat[Lateral acceleration and $\sigma_i$.]{%
        \includegraphics[width=0.48\linewidth]{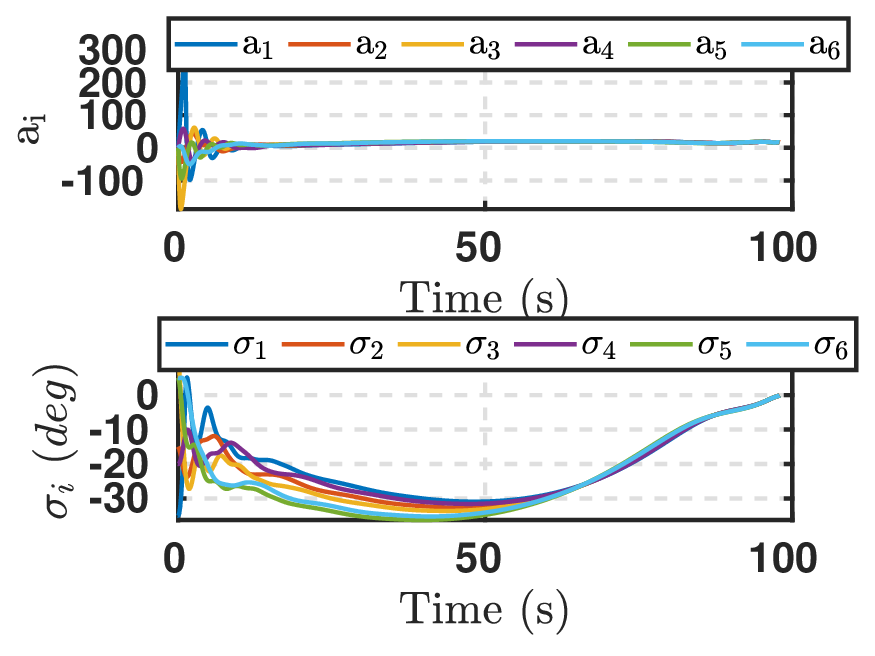}%
        \label{a_sigma_man}
    }\hfill
    \subfloat[Control surface deflections.]{%
        \includegraphics[width=0.48\linewidth]{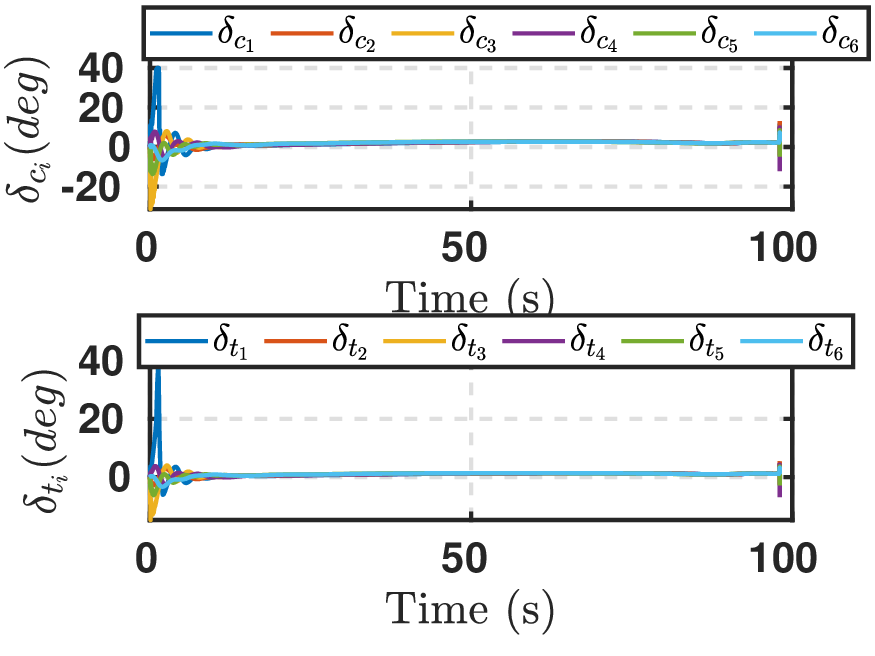}%
        \label{deflection_man}
    }
    \caption{Performance of cooperative pursuers over $\mathcal{G}_{3,2}$ against a maneuvering target.}
    \label{fig:fourfigs}
\end{figure}

Figure \ref{xy_pos_man} illustrates the trajectories of the pursuers as they simultaneously intercept a maneuvering target. All pursuers converge on the target position simultaneously, thereby confirming successful execution of coordinated interception. The time-to-go profiles in Fig.~\ref{tgo_man} further demonstrate that the pursuers reach consensus on their time-to-go estimates, ensuring simultaneous impact for all pursuers. Figure \ref{a_sigma_man} depicts the evolution of the lateral acceleration and lead angle of the pursuers during the engagement, indicating coordinated motion without abrupt variations and thus substantiating both the effectiveness and the stability of the proposed guidance strategy. Figure \ref{deflection_man} shows the corresponding canard and tail deflections, which remain within acceptable bounds, indicating stable system dynamics and satisfactory control performance throughout the engagement.

\begin{figure}[t]
    \centering
    \subfloat[Trajectories of pursuers.]{%
        \includegraphics[width=0.48\linewidth]{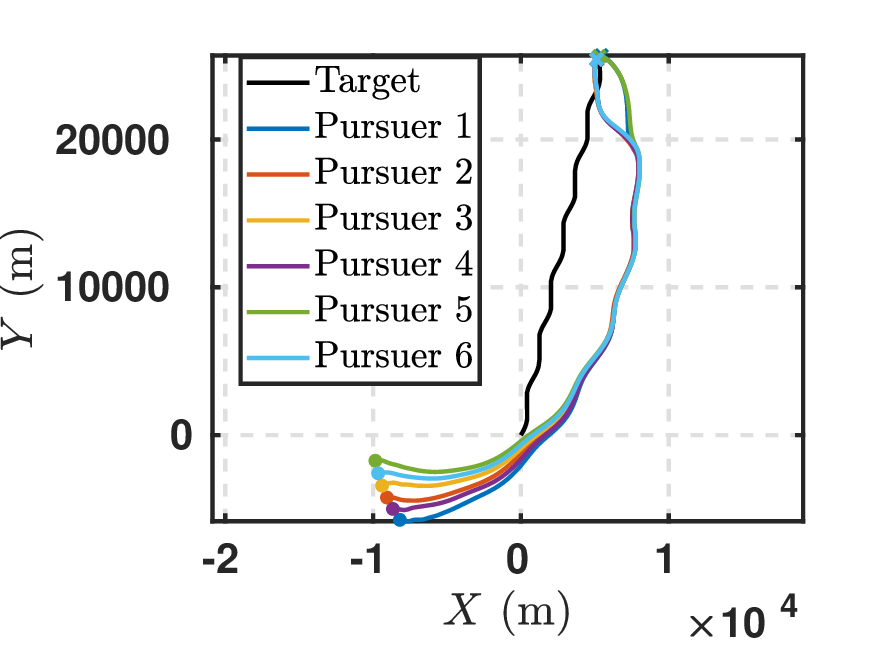}%
        \label{xy_pos_man_est}
    }\hfill
    \subfloat[Time-to-go estimate.]{%
        \includegraphics[width=0.48\linewidth]{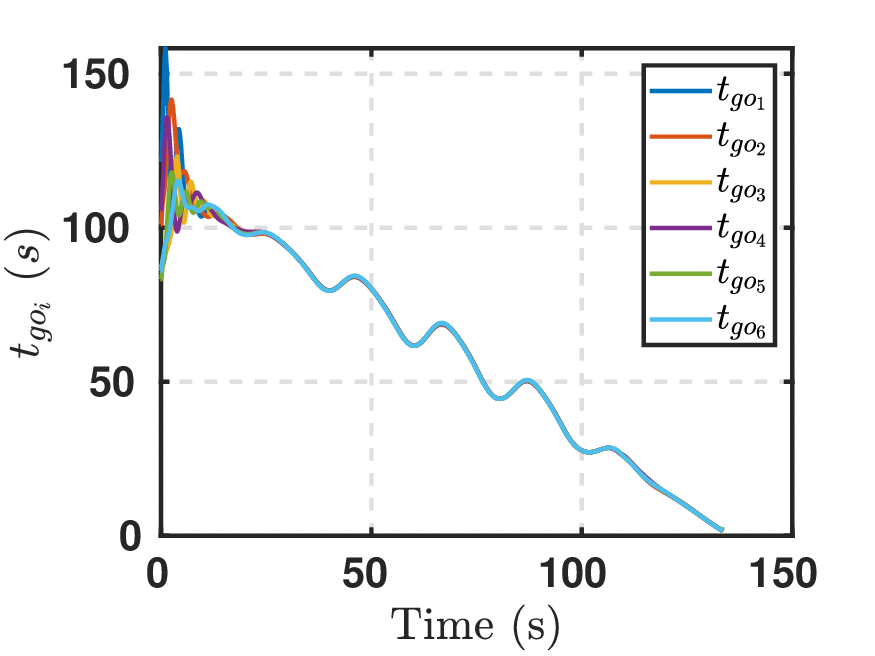}%
        \label{tgo_man_est}
    }\\
    \subfloat[Lateral acceleration and $\sigma_i$.]{%
        \includegraphics[width=0.48\linewidth]{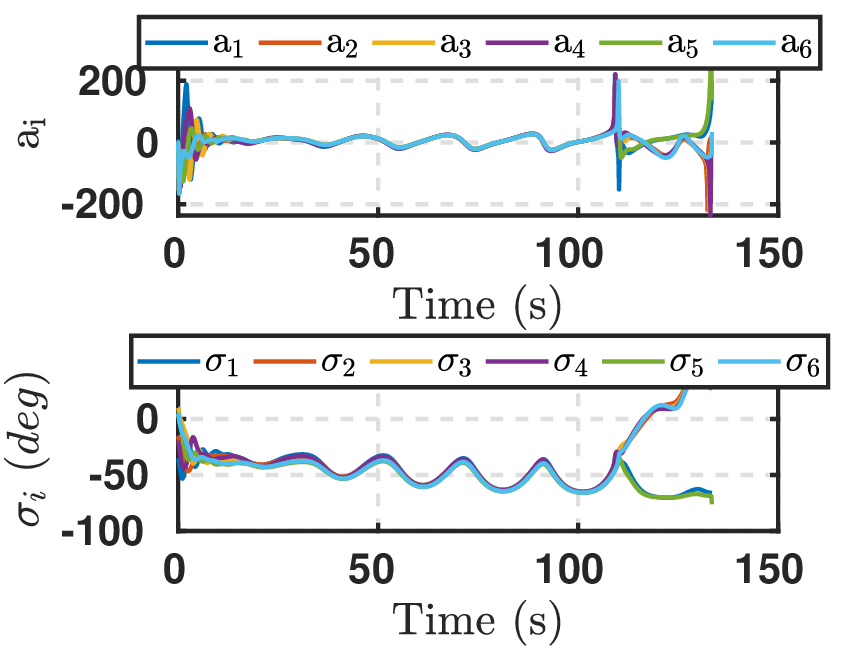}%
        \label{a_sigma_man_est}
    }\hfill
    \subfloat[Control surface deflections.]{%
        \includegraphics[width=0.48\linewidth]{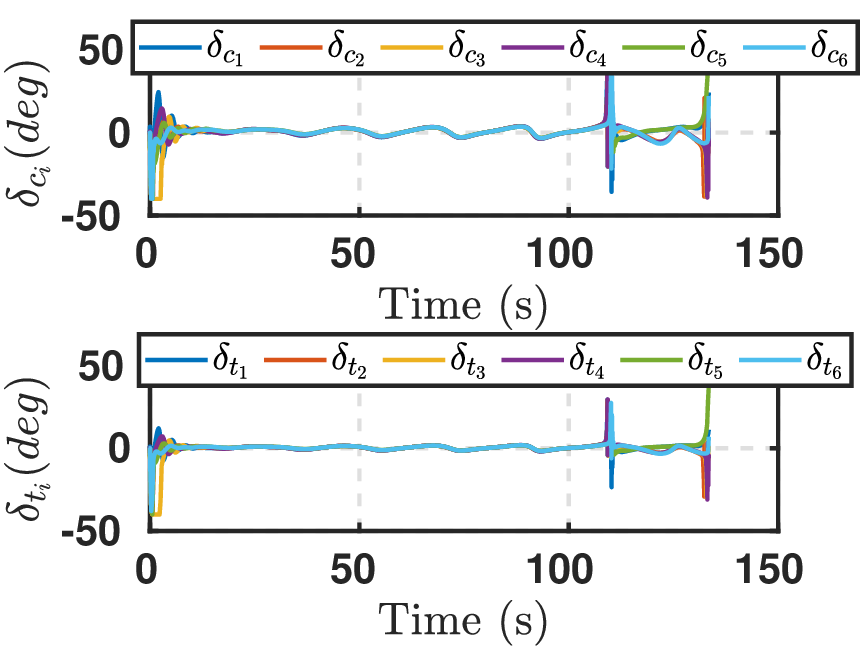}%
        \label{deflection_man_est}
    }
    \caption{Performance of cooperative pursuers over $\mathcal{G}_{3,2}$ against a maneuvering target using NDOB.}
    \label{fig:fourfigs}
\end{figure}

\begin{figure}
    \centering
    \subfloat[$d$ and $\hat{d}=z_1$.]{%
        \includegraphics[width=0.48\linewidth]{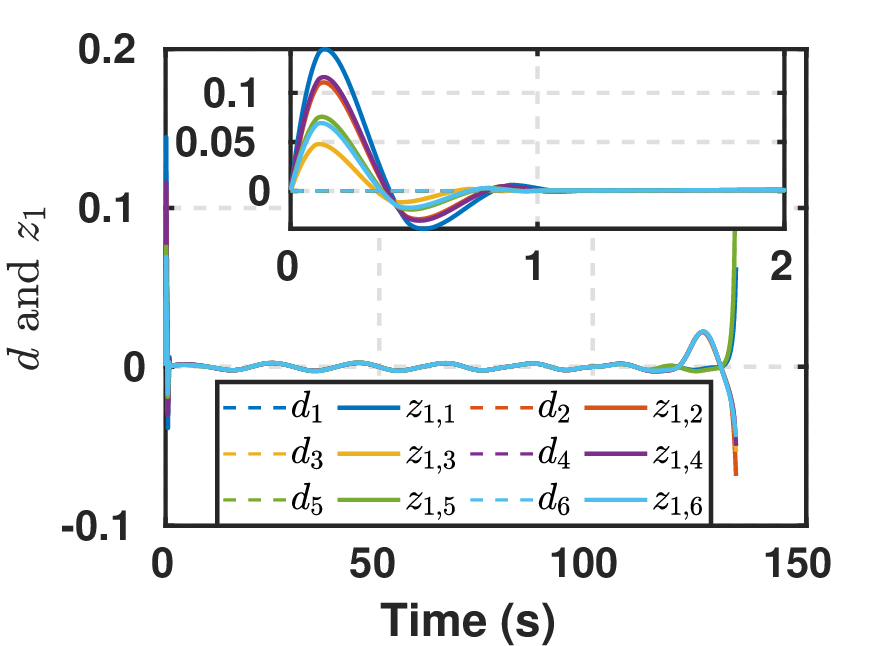}%
        \label{d_z_1}
    }\hfill
    \subfloat[Acceleration.]{%
        \includegraphics[width=0.48\linewidth]{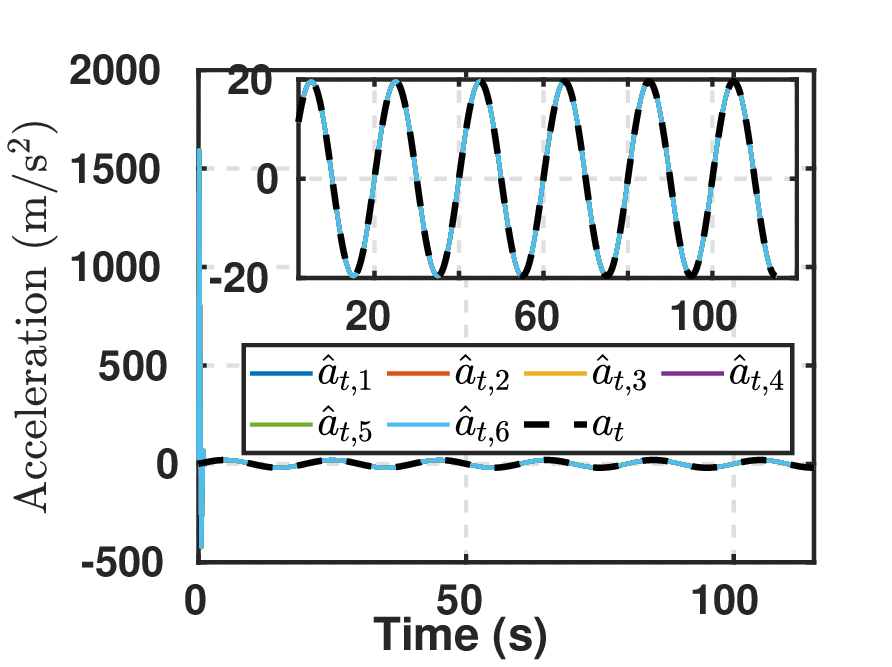}%
        \label{a_t and a_hat}
    }
    \caption{Estimates from NDOB.}
    \label{}
\end{figure}

In practice, the lateral acceleration of the target is not available to the pursuers. Consequently, a nonlinear disturbance observer (NDOB) is next employed to estimate the target’s acceleration, as proposed in \cite{shtessel2007smooth, kumar2021terminal}. A detailed description of the implementation of NDOB is provided in \cite{kumar2021terminal}. As a variation, we next consider a weaving maneuver for the target with an amplitude of $2g$ and a time period of $20$ s. The simulation setup is identical to that of the maneuvering target case, including the initial conditions.
Each pursuer implements an NDOB to obtain an estimate of the target’s acceleration. The results indicate that the maneuvering target is intercepted simultaneously by the cooperative pursuers, as depicted in Fig. \ref{xy_pos_man_est}. Furthermore, Fig.~\ref{tgo_man_est} demonstrates the achievement of consensus in their time-to-go values. The lateral acceleration and lead-angle trajectories, shown in Fig.~\ref{a_sigma_man_est}, exhibit coordinated motion without abrupt variations. Both canard and tail surface deflection commands remain within acceptable bounds, as illustrated in Fig.~\ref{deflection_man_est}. The effectiveness of the NDOB in tracking the disturbance term $d$ is evident from Fig.~\ref{d_z_1}, where it can be seen that accurate tracking is achieved within a finite time of approximately $1$ s (highlighted in the inset of Fig.~\ref{d_z_1}). The observed increasing trend of the term $d$ as the interception approaches is primarily attributed to the decreasing relative distance between the interceptor and the target. Moreover, the NDOB-based estimates closely match the true target acceleration, as shown in Fig.~\ref{a_t and a_hat}.

\section{CONCLUSION}
In this article, we proposed a cooperative guidance strategy to simultaneously intercept a maneuvering target using deviated pursuit guidance. We considered the communication topology as a ring digraph with identical macro-vertices. 
Since we have considered nonlinear kinematics, errors arising from the small-angle approximation were avoided. 
We adopted weighted consensus for the time-to-go values of the interceptors, and we have shown that even with $N/2$ negative edge weights, pursuers achieve consensus in their time-to-go values. Unlike \cite{sinha2025consensus}, we demonstrated that tuning just two design parameters can expand the feasible set of achievable interception times. 
A sensitivity study assessed the effect of variations in control gain on the final interception time. Simulations demonstrate that multiple pursuers synchronize their time-to-go through appropriate aerodynamic surface deflections, enabling simultaneous interception of the maneuvering target. Future work may extend this framework to non-identical macro-vertex structures, while enhancing robustness and adaptability.

\bibliography{References1}

\end{document}